\documentclass[11pt,a4paper]{article}

\usepackage{jheppub}
\usepackage{amsthm}
\usepackage{tikz}
\usetikzlibrary{arrows.meta}

\newtheorem{conjecture}{Conjecture}

\hypersetup{
    linkcolor  = blue,
    citecolor  = blue!55!black,
    urlcolor   = blue!55!black,
    pdftitle   = {Generalizing the Generalized Schur Index Conjectures:
                  Flavored Modular Equations and BPS Monodromy Traces
                  with Surface Defects},
    pdfauthor  = {Anirudh Deb and Yashvinder Singh}
}

\makeatletter
\let\@fpheader\@empty
\makeatother

\newcommand{\SU}{\mathrm{SU}}
\newcommand{\SO}{\mathrm{SO}}
\newcommand{\USp}{\mathrm{USp}}
\newcommand{\su}{\mathfrak{su}}
\newcommand{\so}{\mathfrak{so}}
\DeclareMathOperator{\Tr}{Tr}
\DeclareMathOperator{\tr}{tr}

\newcommand{\calD}{\mathcal{D}}
\newcommand{\calH}{\mathcal{H}}
\newcommand{\calI}{\mathcal{I}}
\newcommand{\calJ}{\mathcal{J}}
\newcommand{\calL}{\mathcal{L}}
\newcommand{\calM}{\mathcal{M}}
\newcommand{\calN}{\mathcal{N}}
\newcommand{\calO}{\mathcal{O}}
\newcommand{\calQ}{\mathcal{Q}}
\newcommand{\calR}{\mathcal{R}}
\newcommand{\calS}{\mathcal{S}}
\newcommand{\calT}{\mathcal{T}}
\newcommand{\calU}{\mathcal{U}}

\newcommand{\bbZ}{\mathbb{Z}}
\newcommand{\bba}{\mathbf{a}}
\newcommand{\bbz}{\mathbf{z}}
\newcommand{\fka}{\mathfrak{a}}
\newcommand{\fkb}{\mathfrak{b}}
\newcommand{\fkc}{\mathfrak{c}}
\newcommand{\fkd}{\mathfrak{d}}

\newcommand{\bbE}{\mathbb{E}}
\newcommand{\etwo}{\mathbb{E}_2}
\newcommand{\efour}{\mathbb{E}_4}
\newcommand{\esix}{\mathbb{E}_6}
\newcommand{\epone}{{E}^{+}_1}
\newcommand{\eptwo}{{E}^{+}_2}
\newcommand{\epthree}{{E}^{+}_3}
\newcommand{\epfour}{{E}^{+}_4}
\newcommand{\emone}{{E}^{-}_1}
\newcommand{\emtwo}{{E}^{-}_2}
\newcommand{\emthree}{{E}^{-}_3}
\newcommand{\emfour}{{E}^{-}_4}

\newcommand{\sindex}{\hat{\mathcal{Z}}}
\newcommand{\bbS}{\mathbb{S}}
\newcommand{\can}{{\bbS_1}}

\newcommand{\seref}[1]{\hyperref[#1]{Section~{\normalfont\ref*{#1}}}}
\newcommand{\apref}[1]{\hyperref[#1]{Appendix~{\normalfont\ref*{#1}}}}
\newcommand{\figref}[1]{\hyperref[#1]{Figure~{\normalfont\ref*{#1}}}}
\newcommand{\tabref}[1]{\hyperref[#1]{Table~{\normalfont\ref*{#1}}}}
\newcommand{\conref}[1]{\hyperref[#1]{Conjecture~{\normalfont\ref*{#1}}}}

\preprint{%
    \begin{tabular}{@{}r@{}}
        IPMU26-0049 \\
        YITP-SB-2026-24
    \end{tabular}%
}
\title{Generalizing the Generalized Schur Index Conjectures:\\
\large Flavored Modular Equations and BPS Monodromy Traces\\
with Surface Defects}

\author[1]{Anirudh Deb}
\author[2]{and Yashvinder Singh}

\emailAdd{anirudh.deb@ipmu.jp}
\emailAdd{yashvinder.singh@stonybrook.edu}

\affiliation[1]{%
    Kavli Institute for the Physics and Mathematics of the Universe (WPI),
    The University of Tokyo Institutes for Advanced Study, The
    University of Tokyo, Kashiwa, Chiba 277-8583, Japan%
}
\affiliation[2]{%
    C. N. Yang Institute for Theoretical Physics, Stony Brook University,\\
    Stony Brook, NY 11794-3840, USA%
}

\abstract{
    The Schur index of a four-dimensional $\mathcal N=2$
    superconformal field theory counts protected local operators,
    including those in the Higgs branch chiral ring. The conjecture of C\'ordova and Shao relates this index to the
    spectrum of massive BPS particles on the Coulomb branch.
    In several examples, the recently introduced generalized
    Schur index interpolates continuously between the Schur
    indices of distinct superconformal field theories.
    It is conjectured to satisfy a modular linear differential
    equation whose order is independent of the
    parameter $\alpha$.
    At certain negative integer values of $\alpha$, a proposed
    generalization of the C\'ordova--Shao conjecture relates
    the generalized Schur index to traces of powers of the BPS
    monodromy, connecting it to the vacuum characters of vertex
    operator algebras identified by Kim and Song.
    In this work, we extend these investigations in two
    directions.
    We conjecture that this independence of the order 
from $\alpha$ extends to flavored modular differential
equations as well. We support this conjecture by constructing
    flavored modular differential equations for several
    theories.
    Among their solutions, we identify flavored characters
    of non-vacuum modules of these vertex operator algebras.
    We further provide evidence that certain non-vacuum
solutions are reproduced by traces of powers of the BPS
monodromy in the presence of surface defects.
}
\begin{document}
\maketitle

\section{Introduction}
\label{s:intro}

Protected observables have played an important role in
the study of strongly coupled supersymmetric quantum field
theories. Among these, superconformal indices have proven
particularly useful, as they encode nontrivial information
about the operator spectrum while remaining invariant under
exactly marginal deformations
\cite{Romelsberger:2005eg,Kinney:2005ej}.

In four-dimensional $\calN=2$ superconformal field theories
(SCFTs), a particularly interesting limit of the superconformal
index is the Schur index
\cite{Dolan:2008qi,GaddeQYM,Gadde:2011uv}. It counts protected
local operators at the conformal point, including those in the
Higgs branch chiral ring. The discovery that these operators
admit a two-dimensional chiral algebra description
\cite{Beem:2013sza} has led to a wealth of new insights into
the structure of four-dimensional $\calN=2$ SCFTs. In particular,
the identification of the Schur index with the vacuum character
of the associated chiral algebra provides a natural setting
in which to study its modular properties.

Remarkably, C\'ordova and Shao conjectured that the Schur
index admits an alternative description in terms of the
spectrum of massive BPS particles at a generic point on the
Coulomb branch \cite{Cordova:2015nma}. More precisely, their
conjecture states that
\begin{equation}
    \sindex(q)=(q;q)_\infty^{2r}\,\Tr M(q)^{-1},
\end{equation}
where $r$ is the rank of the Coulomb branch and $M(q)$ is
the quantum monodromy operator constructed from the BPS
spectrum.

It is natural to consider a generalization of this relation
involving other integer powers of the quantum monodromy
operator. In \cite{Deb:2025ddc}, it was proposed that such a
generalization is provided by a one-parameter family of
limits of the superconformal index, referred to as the
generalized Schur index
\cite{Cecotti:2015lab,Deb:2025ypl,Zeev:2026alb}.
The generalized Schur index $\sindex(q,\alpha)$ depends on
a continuous parameter $\alpha$ and interpolates between the
ordinary Schur index at $\alpha=1$ and the massive limit
$(q;q)_\infty^{2r}$ at $\alpha=0$.

An interesting feature of this family is that, in several
examples, varying $\alpha$ in the gauge integral of one
theory reproduces the Schur indices of other SCFTs,
including strongly coupled theories with no known $\calN=2$
Lagrangian description
\cite{Deb:2025ypl,MinahanNemeschanskyE6,MinahanNemeschanskyEn}.
In several cases, these identifications extend to flavored
indices upon a suitable specialization of the flavor
fugacities \cite{Deb:2025ypl,Deb:2025ddc,Pan:2025vyu}.
We emphasize that it is the index that interpolates between
different theories. For generic $\alpha$, even the unflavored
expansion coefficients need not be integers.
The parameter $\alpha$ also has a proposed interpretation on
the Coulomb branch. In our conventions, the C\'ordova--Shao
formula at $\alpha=1$ involves the trace of $M^{-1}$, where
$M$ is the BPS monodromy. At certain negative integers
$\alpha=-p$, the generalized Schur index is conjecturally
related to the trace of the positive power $M^p$ of the
same monodromy \cite{Cecotti:2015lab,Kim:2024dxu,Deb:2025ddc}.
Comparisons of $q$-series support this proposal in several
Argyres--Douglas theories \cite{Deb:2025ddc}.
In applying the proposal to theories related by interpolation,
one must normalize $\alpha$ separately for each theory so that
its own Schur point lies at $\alpha=1$.

Another interesting observation of \cite{Deb:2025ddc} is
that the generalized Schur index, upon including a suitable
vacuum prefactor, satisfies a modular linear differential
equation (MLDE) in several examples. While the coefficients
of the MLDE depend on $\alpha$, its order remains unchanged
for generic values of $\alpha$.

In this paper, we extend the above investigations in two
directions. We study the modular differential equations
satisfied by the flavored generalized Schur index and
investigate the role of surface defects in the conjectural
correspondence with traces of powers of the BPS monodromy.
These two directions are closely related. We find evidence
that certain non-vacuum solutions of the flavored modular
differential equations are reproduced by monodromy traces
in the presence of surface defects.

For $\alpha=1$ (when the generalized Schur index reduces to
the ordinary Schur index), the physical interpretation of
some of the other solutions is particularly clear. Up to a
vacuum prefactor, the Schur index is the vacuum character of
the vertex operator algebra (VOA) associated with the
four-dimensional theory \cite{Beem:2013sza}. The characters
of other modules of the same VOA can be obtained by inserting
superconformal surface defects
\cite{Cordova:2017mhb,PanPeelaers1710,BianchiLemos}.

The characters of ordinary modules satisfy a common MLDE
provided the VOA is quasi-lisse
\cite{Arakawa:2016hkg}, as expected from the Higgs branch
conjecture \cite{Beem:2017ooy}. The other solutions of the
MLDE also enter the high-temperature expansion of the Schur
index through a modular transformation
\cite{ArabiArdehali:2023bpq}. These observations motivate
us to seek a four-dimensional interpretation of the
non-vacuum solutions for generic $\alpha$.

For generic $\alpha$, we have no such VOA description.
Nevertheless, in the examples studied in \cite{Deb:2025ddc},
the coefficients of the MLDE vary with $\alpha$ while its
order remains fixed. Interestingly, these coefficients are
polynomials in $\alpha$, even when the coefficients of the
index are complicated rational functions of $\alpha$.
Once the MLDE is known, one can generically reconstruct
the $q$-expansion of the index from its leading term.
Moreover, one can study the other solutions of the same
equation, which at special values of $\alpha$ may be
identified with characters of non-vacuum modules of the
corresponding VOAs.

Let us state more precisely the two conjectures of
\cite{Deb:2025ddc} that motivate our work. We write
$\sindex(q,\alpha)$ for the index with all flavor fugacities set
to one and $\chi_\alpha(q)$ for the same index with the vacuum
prefactor included.

\begin{conjecture}
    \label{conj:MLDE}
    For a four-dimensional $\calN=2$ SCFT, $\chi_\alpha$
    satisfies a possibly twisted MLDE whose coefficients
    depend on $\alpha$ and whose order is independent of
    $\alpha$ for generic values of the parameter.
\end{conjecture}

\begin{conjecture}
    \label{conj:trace_monodromy}
    For an Argyres--Douglas theory \cite{AD1995,APSW1996} of type $(A_1,G)$
    and rank $r$, the
    generalized Schur partition function is related to traces of higher
    powers of the quantum monodromy operator $M(q)$ by
    \begin{equation}
        \label{eq:generalized-schur-monodromy-conjecture}
        \sindex(q,\alpha)=(q;q)_\infty^{2r}\,\Tr M(q)^{-\alpha},
        \qquad
        \alpha\in\mathbb{Z}_{\leq 1},
        \qquad
        \alpha>\alpha^*,
    \end{equation}
    where $\alpha^*$ is the first value in the sequence
    $-1,-2,\ldots$ at which the trace fails to define a convergent
    $q$-series.
\end{conjecture}

In \cite{Chandra:2025qpv}, \conref{conj:MLDE} was proved for
$\USp(2N)$ SQCD with $2N+2$ fundamental hypermultiplets
by showing that the generalized Schur partition function
satisfies an MLDE of order $N+1$. The authors also discussed
how their contour integral approach might be extended to
other theories. A proof of \conref{conj:MLDE} based on a
different approach has been proposed in \cite{Deb:FixedOrder}
for Lagrangian $\calN=2$ SCFTs with a compact connected gauge
group and semisimple gauge algebra of positive rank.\footnote{The
proposed proof was developed by one of the authors with
extensive use of AI. The manuscript is in preparation and
is intended for submission to
\href{https://hexagonmath.org/}{Hexagon}.}
As for \conref{conj:trace_monodromy}, the restriction on
$\alpha$ arises because traces of arbitrarily high powers
of the quantum monodromy operator need not define convergent
$q$-series.

In this paper, we propose an extension of each of these
conjectures.

\paragraph{Flavored modular differential equations.}
For $\alpha=1$, relations among operators in the associated
VOA give rise to differential equations involving derivatives
with respect to both $q$ and the flavor fugacities
\cite{Zheng:2022zkm,Pan:2023jjw}. Motivated by these results,
we propose the following extension of \conref{conj:MLDE}.

\begin{conjecture}
    \label{conj:flavored-fixed-order}
    For generic $\alpha$, the flavored generalized Schur character
    $\chi_\alpha(q;\bba)$ satisfies a flavored modular linear
    differential equation (FMLDE) of the same order in $q$ as the
    unflavored MLDE of \conref{conj:MLDE}. The equation retains all
    independent flavor fugacities and reduces to the unflavored
    MLDE upon setting them to one.
\end{conjecture}

We provide evidence for this conjecture by constructing
flavored MLDEs for several rank-one and rank-two theories.
In selected examples, we also study their solution spaces
and the additional constraints imposed by modular
transformations. We find that retaining the flavor
fugacities allows us to distinguish non-vacuum solutions
that coincide in the unflavored limit.

\paragraph{Surface defects and monodromy traces.}
At a generic point on the Coulomb branch, a half-BPS
surface defect $\bbS$ can support extra BPS states.
These include two-dimensional particles confined to the
defect and solitons interpolating between its distinct
vacua. The proposed infrared formula for the defect Schur
index incorporates these states, together with the
four-dimensional BPS particles, through the monodromy
$M_{\bbS}$ of the coupled 2d--4d system
\cite{Cordova:2017ohl}.

Our second proposal extends \conref{conj:trace_monodromy}
to surface defects. We keep the defect fixed and vary the
power of the monodromy. In the conventions of
\seref{s:monodromy}, the quantity we compute is
\begin{equation}
    \label{eq:intro-defect-trace}
    \calI_{\bbS}^{(p)}(q;\bba)
        =(q;q)_\infty^{2r}\,
    \Tr_{\mathrm{QT},\bba}\!\left[\tr_{\mathrm{vac}}
    \bigl(M_{\bbS}(q)^p\bigr)\right],
    \qquad \alpha=-p.
\end{equation}
Here $\tr_{\mathrm{vac}}$ sums over defect vacua and
$\Tr_{\mathrm{QT},\bba}$ projects onto terms of zero electromagnetic
charge, retaining their flavor dependence.
The proposed formula for the ordinary defect Schur index corresponds
to $p=-1$. Here we study positive integer powers for which the traces exist.

\begin{conjecture}
    \label{conj:defect-monodromy}
    In the Argyres--Douglas examples studied here, at suitable
    positive integers $p$ for which the traces exist, certain non-vacuum solutions of the
    modular differential equations obeyed by the bulk character
    at $\alpha=-p$ are obtained from the defect traces
    $\calI_{\bbS}^{(p)}(q;\bba)$ in \eqref{eq:intro-defect-trace},
    with a suitable choice of surface defect and the appropriate
    normalization of the leading power of $q$ and flavor fugacities.
\end{conjecture}

We provide evidence for this conjecture by computing
monodromy traces directly from the BPS spectra and comparing
their $q$-expansions with solutions of the corresponding
MLDEs. Additional solutions can be obtained by spectral
flow. In several examples, we identify these solutions
with flavored characters of non-vacuum modules of the VOAs
whose vacuum characters arise from the bulk monodromy
traces \cite{Kim:2024dxu}.

\paragraph{Outlook.}
The most immediate open problem is to prove the conjectures
discussed in this paper. In the case of
\conref{conj:flavored-fixed-order}, a natural starting point
would be to explore whether the techniques developed in
\cite{Chandra:2025qpv,Deb:FixedOrder} can be extended to
the flavored case.

From a computational perspective, one of the main
difficulties in extending our analysis to higher-rank
theories is the rapid growth in the number of terms allowed
in the ansatz for the FMLDEs. It would therefore be desirable
to understand how the structure of these equations can be
constrained directly from the integral representation of
the generalized Schur index.

As for \conref{conj:defect-monodromy}, an important open
problem is to determine whether bulk and defect monodromy
traces span the solution space of the corresponding system
of flavored modular differential equations. In this work, we have restricted our
analysis of defect monodromies to canonical surface defects.
A natural extension is to consider higher canonical surface
defects and determine which additional solutions they
reproduce.

Line defect insertions provide another way of accessing
non-vacuum characters \cite{Cordova:2016uwk}. It would be
interesting to study their role in traces of higher powers
of the BPS monodromy \cite{Cecotti:2015lab} and to determine
which solutions of the FMLDEs can be obtained in this way.

Finally, different powers of the same BPS monodromy can
give rise to vacuum characters of different VOAs
\cite{Kim:2024dxu}. The possibility of accessing other
modules through surface defects was also noted in
\cite{Kim:2024dxu}. Our explicit computations suggest
that keeping the surface defect fixed and varying the
power of the monodromy gives rise to characters of
non-vacuum modules of these different VOAs. It would
be interesting to understand the relation between this
observation and the recent extension of the 2d/2d
correspondence to higher $R$-twistings
\cite{Rastelli:2025nyn,Kim:2026thh}.

\paragraph{Organization of the paper.}
In \seref{s:modularity}, we review the generalized Schur
index and its modular properties. In \seref{s:fmlde}, we construct
flavored MLDEs for several theories and study their
solution spaces in selected examples. In \seref{s:monodromy},
we investigate the relation between solutions of these
differential equations and traces of powers of the BPS
monodromy with and without surface defects. Our notation
and conventions are collected in \apref{a:notations}.

\section{Generalized Schur index and modularity}
\label{s:modularity}

In this section, we discuss the modular properties
of the generalized Schur index. Consider a Lagrangian four-dimensional
$\mathcal{N}=2$ SCFT with gauge group $G$ of rank $r$ and flavor
symmetry group $G_F$.
We denote the corresponding gauge and flavor
fugacities by $\bbz$ and $\bba$, respectively. The generalized
Schur index is defined as \cite{Deb:2025ypl}
\begin{equation}
    \label{e:gsi}
    \sindex(q,\alpha;\bba)
    = (q;q)_\infty^{2(1-\alpha)r}
    \frac{
        \displaystyle \oint [d\bbz]\,
        \Delta(\bbz)^\alpha
        \calI_{\mathrm{vec}}(q,\bbz)^\alpha
        \calI_{\mathrm{matter}}(q,\bbz,\bba)^\alpha
    }{
        \displaystyle \oint [d\bbz]\,\Delta(\bbz)^\alpha
    }\,,
\end{equation}
where the vector and hypermultiplet contributions are given by
the plethystic exponentials of their respective single-letter indices,
\begin{align}
    \calI_{\mathrm{vec}}(q,\bbz)
    &= \operatorname{PE}\left[
        -\frac{2q}{1-q}\,\chi^G_{\mathrm{adj}}(\bbz)
    \right], \\
    \calI_{\mathrm{matter}}(q,\bbz,\bba)
    &= \operatorname{PE}\left[
        \frac{\sqrt{q}}{1-q}\,
        \chi^{G\times G_F}_{R_{\mathrm{mat}}}(\bbz,\bba)
    \right].
\end{align}
Here, $R_{\mathrm{mat}}$ denotes the representation of
$G\times G_F$ furnished by the half-hypermultiplets.
The integration is over the maximal torus of $G$, with
\begin{equation}
    [d\bbz] = \prod_{i=1}^{r}\frac{dz_i}{2\pi i z_i},
    \qquad
    \Delta(\bbz)
    = \frac{1}{|W_G|}
    \prod_{\beta\in\Phi_G}\left(1-\bbz^\beta\right),
\end{equation}
where $W_G$ and $\Phi_G$ denote the Weyl group and the root system
of $G$, respectively. We use the conventions
\begin{equation}
    \operatorname{PE}[f(x)]
    = \exp\left(\sum_{n=1}^{\infty}\frac{1}{n}
    f(x^n)\right),
    \qquad
    (x;q)_\infty = \prod_{n=0}^{\infty}(1-xq^n).
\end{equation}
The denominator in \eqref{e:gsi} ensures that the constant term in the
$q$-expansion of the generalized Schur index is $1$.
At $\alpha=1$, we recover the ordinary Schur index,
while at $\alpha=0$, the index reduces to $(q;q)_\infty^{2r}$,
the Schur index of $r$ free vector multiplets.
For values of $\alpha$ outside the domain of convergence of
the integral, we understand \eqref{e:gsi} by analytic
continuation in $\alpha$, whenever such a continuation exists.

It was also conjectured in \cite{Deb:2025ypl} that a necessary
condition for the generalized Schur indices
of two theories $\mathcal{T}_1$ and $\mathcal{T}_2$
of Coulomb branch rank $r$ to be related by
\begin{equation}
    \sindex_{\mathcal{T}_2}(q,1)
    =\sindex_{\mathcal{T}_1}(q,\alpha)
\end{equation}
is that their 4d central charges $c_{4d}^{(1)}$,
$c_{4d}^{(2)}$ and the Coulomb branch scaling dimensions
$\Delta_i^{(1)}$, $\Delta_i^{(2)}$, with
$i=1,\ldots,r$, are related as follows
\begin{equation}
    \label{eq:cdeltaconj}
    c_{4d}^{(2)}
    =c_{4d}^{(1)}\alpha
    +\frac{1}{6}(1-\alpha)r\,,
    \qquad
    \Delta^{(2)}_i=(\Delta^{(1)}_i-1)\alpha+1.
\end{equation}

Following the analysis of modularity at the Schur point
\cite{Razamat:2012uv}, we first determine the vacuum prefactor
for the generalized index.
Recall that, under the 4d/2d correspondence, a hypermultiplet
and a vector multiplet contribute $-1$ and $-2$, respectively,
to the two-dimensional central charge. Thus, for a Lagrangian
theory, we have
\begin{equation}
    c_{2d}=-n_{\mathrm{h}}-2n_{\mathrm{v}},
\end{equation}
where $n_{\mathrm{h}}$ and $n_{\mathrm{v}}$ denote the effective
numbers of hypermultiplets and vector multiplets, respectively.
Raising the vector and hypermultiplet contributions in
\eqref{e:gsi}, together with their respective vacuum
prefactors, to the power $\alpha$ rescales their vacuum
exponents by $\alpha$. Furthermore, the additional factor
$(q;q)_\infty^{2(1-\alpha)r}$ contributes to the vacuum
exponent as $(1-\alpha)r$ free vector multiplets.
This motivates the definition of the generalized
two-dimensional central charge
\begin{equation}
    \label{e:generalized-central-charge}
    \begin{aligned}
        c_{2d}(\alpha)
        &=-\alpha n_{\mathrm{h}}-2\alpha n_{\mathrm{v}}
        -2(1-\alpha)r\\
        &=\alpha c_{2d}-2(1-\alpha)r,
    \end{aligned}
\end{equation}
in agreement with \eqref{eq:cdeltaconj} upon using
$c_{2d}=-12c_{4d}$. Accordingly, we define the generalized Schur character
\begin{equation}
    \label{e:generalized-character}
    \chi_\alpha(q;\bba)
    =q^{-\frac{c_{2d}(\alpha)}{24}}
    \sindex(q,\alpha;\bba).
\end{equation}
In the unflavored limit, we write
$\chi_\alpha(q)=\chi_\alpha(q;\mathbf{1})$.
No VOA is assumed for generic $\alpha$.

The high-temperature behavior of the generalized Schur index
can be studied following the analysis of the ordinary Schur
index in \cite{DiPietroKomargodski,ArabiArdehali:2023bpq}
(see also~\cite{Buican:2015hsa} for the small-circle limit of
Argyres--Douglas indices and~\cite{Pan:2024bne} for the modular
analysis of flavored Schur indices).
Turning off the flavor fugacities and setting $q=e^{-\beta}$,
we consider the high-temperature limit $\beta\to 0$ at
fixed $\alpha>0$. Assuming that the trivial gauge holonomy is a dominant saddle,
we expect
\begin{equation}
    \label{e:generalized-cardy}
    \lim_{\beta\to 0}
    \beta\log\sindex(e^{-\beta},\alpha)
    =
    \frac{\pi^2}{3}
    \left[
    \alpha(n_{\mathrm{h}}-n_{\mathrm{v}})-(1-\alpha)r
    \right].
\end{equation}
This follows by evaluating the plethystic exponentials
at the dominant gauge-holonomy saddle and using
$\log(q;q)_\infty\sim-\pi^2/(6\beta)$.
Each hypermultiplet and vector multiplet contributes
$\alpha\pi^2/(3\beta)$ and $-\alpha\pi^2/(3\beta)$,
respectively, while the prefactor
$(q;q)_\infty^{2(1-\alpha)r}$ gives the remaining
contribution. We conjecture that this high-temperature behavior
extends to non-Lagrangian SCFTs upon identifying
$n_{\mathrm{h}}-n_{\mathrm{v}}=24(c_{4d}-a_{4d})$
and assuming analogous dominance conditions.

This behavior is consistent with the following
$\alpha$-dependent central charges proposed in
\cite{Deb:2025ypl},
\begin{equation}
    \label{e:generalized-4d-central-charges}
    \begin{aligned}
        a_{4d}(\alpha)
        &=\alpha a_{4d}(1)
        +\frac{5}{24}(1-\alpha)r,\\
        c_{4d}(\alpha)
        &=\alpha c_{4d}(1)
        +\frac{1}{6}(1-\alpha)r.
    \end{aligned}
\end{equation}
Indeed, these satisfy
\begin{equation}
    24\bigl(c_{4d}(\alpha)-a_{4d}(\alpha)\bigr)
    =
    \alpha(n_{\mathrm{h}}-n_{\mathrm{v}})-(1-\alpha)r.
\end{equation}

Let us now relate the high-temperature behavior of the
generalized Schur index to the modular properties of the
corresponding character. Assuming \conref{conj:MLDE},
let $\mathcal{D}^{(n)}$ be a modular linear differential
operator (MLDO) of order $n$ that annihilates the unflavored
generalized Schur character $\chi_\alpha(q)$. We denote
by $\{\mathcal X_i\}$ a basis of solutions, with
$\mathcal X_0(\tau)=\chi_\alpha(q)$ and $q=e^{2\pi i\tau}$,
\begin{equation}
    \mathcal{D}^{(n)}\mathcal X_i(\tau)=0,
    \quad i\in\{0,1,\dots,n-1\}.
    \label{e:sample-mlde}
\end{equation}

The solutions form a vector-valued modular
function of weight $k=0$ and transform as
\begin{equation}
    \mathcal X_i\left(\frac{\fka\tau+\fkb}{\fkc\tau+\fkd}\right)
    =(\fkc\tau+\fkd)^k
    {\rho(\gamma)}^j_{\ i}\mathcal X_j(\tau),
    \qquad
    \gamma=\begin{pmatrix}
        \fka & \fkb\\ \fkc & \fkd
    \end{pmatrix}\in H.
\end{equation}
Here $\rho$ is an
$n$-dimensional representation of the modular group
$H\subseteq\mathrm{SL}(2,\bbZ)$ under which
the MLDE is covariant. For an untwisted MLDE with
$H=\mathrm{SL}(2,\bbZ)$, we denote
\begin{equation}
    \rho\left(\begin{pmatrix}
        0 & -1\\ 1 & 0
    \end{pmatrix}\right)=S,\qquad
    \rho\left(\begin{pmatrix}
        1 & 1\\ 0 & 1
    \end{pmatrix}\right)=T,
\end{equation}
where $S$ and $T$ satisfy $S^2=(ST)^3=\mathbf{1}$.

The modular $S$ transformation relates the high-temperature
behavior of the generalized Schur index to the indicial
exponents of the corresponding MLDE. In particular, for
an untwisted MLDE, setting $\tau=i\beta/(2\pi)$, we have
\begin{equation}
    \mathcal X_0(\tau)
    =\sum_{j=0}^{n-1}S^j_{\ 0}\mathcal X_j(-1/\tau),
    \qquad
    \widetilde q=e^{-4\pi^2/\beta}.
\end{equation}
Comparing the leading exponential behavior with
\eqref{e:generalized-cardy}, we find that the smallest
indicial exponent contributing to the modular transform
of the generalized Schur character is
\begin{equation}
    \label{e:cardy-indicial-exponent}
    2\bigl(a_{4d}(\alpha)-c_{4d}(\alpha)\bigr),
\end{equation}
assuming that the relevant exponents are real and that
the leading contributions do not cancel. For twisted MLDEs,
the relevant indicial exponents are those of the
$S$-transformed equation \cite{Beem:2017ooy,ArabiArdehali:2023bpq}.
We emphasize that the dominance assumption underlying
\eqref{e:generalized-cardy} need not hold in general.
When it fails, the leading high-temperature behavior
need not be determined solely by the central charges
$a_{4d}(\alpha)$ and $c_{4d}(\alpha)$.

Before turning to flavored differential equations, let us recall
how one can use the generalized Schur index to find its MLDE
and, conversely, use the MLDE to compute the index
\cite{Deb:2025ddc}.

The most direct approach is to expand the integrand of
\eqref{e:gsi} in powers of $\sqrt{q}$ and perform the gauge
integral at each order, keeping $\alpha$ arbitrary. This is particularly
useful in rank one, where one can often evaluate the integrals
explicitly. At higher rank they can quickly become cumbersome.

For positive integer $\alpha$, the calculation simplifies.
At each order in $\sqrt{q}$ the integrand is a Laurent
polynomial in the gauge fugacities, so the integral simply
picks out its constant term in these variables. We can thus
compute the index at several positive integer values of
$\alpha$ and try to reconstruct the dependence of each
coefficient on $\alpha$. This is particularly useful when
we only need the first few terms of the index.

If we need many terms, it is often easier to find the MLDE
first. In the examples studied in \cite{Deb:2025ddc}, the
coefficients of the index are increasingly complicated
rational functions of $\alpha$, whereas the coefficients
of the MLDE are polynomials of relatively low degree in
$\alpha$.

Suppose we know the order of the unflavored MLDE. At each
of several positive integer values of $\alpha$, we write
down the most general monic MLDE of this order for the
relevant modular group. Substituting the expansion of the
character \eqref{e:generalized-character} and equating
powers of $q$ gives linear equations for the unknown
coefficients. We can then use polynomial interpolation to
obtain a candidate equation for general $\alpha$ and test it
at other values of $\alpha$ and against higher orders of
the index computed independently from the integral.

Once we know the equation, we can reverse the procedure.
For generic $\alpha$, the leading term
$q^{-c_{2d}(\alpha)/24}$ fixes the vacuum solution, and
the MLDE determines each successive coefficient in terms
of the preceding ones. Removing the vacuum prefactor gives
the generalized Schur index. In particular, we can continue
the resulting coefficients to negative values of $\alpha$
where they are finite, even when the original integral
diverges.

\section{Flavored modular differential equations}
\label{s:fmlde}

At $\alpha=1$, null states of the associated VOA give rise to
partial differential equations in the modular parameter and
the flavor fugacities \cite{Zheng:2022zkm,Pan:2023jjw}.
The coefficients of these flavored modular linear differential
equations (FMLDEs) involve ordinary and twisted Eisenstein series
(see also~\cite{GaberdielKeller} for earlier work on modular
covariant differential operators for elliptic genera).
Modular transformations can generate additional equations,
while shifts of the flavor fugacities associated with spectral
flow can generate new solutions \cite{Pan:2023jjw,LiLiYan,PanZeng}.
In several examples, Schur indices with surface defect insertions
have been shown to satisfy the same system of FMLDEs as the
vacuum character \cite{Zheng:2022zkm,Pan:2024hcz,Pan:2024epf}.

One way to construct FMLDEs is to use the $q$-expansion
of the generalized Schur character. We follow this approach
for the free hypermultiplet and the rank-one gauge theories
considered below.

Following \cite{Zheng:2022zkm,Pan:2023jjw}, we assign
weight two to each modular derivative and weight one to
each logarithmic flavor derivative $D_i=a_i\partial_{a_i}$.
The twisted Eisenstein series $E_k^\pm(a)$ introduced in
\apref{a:notations} are assigned weight $k$.
Motivated by the form of the unflavored MLDE, we are
particularly interested in FMLDEs that are monic in the
modular derivative. We therefore consider an ansatz of
the form
\begin{equation}
    \label{eq:general-fmlde-ansatz}
    \calD_\alpha
    =D_q^{(n)}
    +\sum_{k=0}^{n-1}
    \mathcal{F}_{2(n-k)}^{(\alpha)}\circ D_q^{(k)},
\end{equation}
where $D_q^{(0)}=1$ and $\mathcal{F}_w^{(\alpha)}$
denotes a differential operator in the flavor fugacities
of total weight $w$. Its coefficients are constructed
from modular forms, twisted Eisenstein series and their
derivatives, and may depend on $\alpha$. With these
assignments, every term in \eqref{eq:general-fmlde-ansatz}
has total weight $2n$. We refer to $n$ as the order of
the FMLDE in $q$.

More generally, flavored characters may satisfy additional
differential equations that need not take the form
\eqref{eq:general-fmlde-ansatz}. As we will see below,
such equations can arise, for instance, from modular
transformations of the original FMLDE.
For a given theory, we constrain the ansatz using the
flavor symmetry, the relevant modular subgroup and the
requirement that the unflavored limit reproduces the
corresponding MLDE. We then impose
\begin{equation}
    \calD_\alpha\chi_\alpha(q;\bba)=0
\end{equation}
order by order in $q$, retaining the full dependence on
the flavor fugacities. This yields a system of linear
equations for the undetermined coefficients. The resulting
FMLDEs can be tested at higher orders in the $q$-expansion.

\subsection{Free hypermultiplet}

Let us illustrate this procedure for a free hypermultiplet.
Since we have $n_{\mathrm{h}}=1$,
$n_{\mathrm{v}}=0$ and $r=0$,
\eqref{e:generalized-central-charge} gives
$c_{2d}(\alpha)=-\alpha$. With the flavor fugacity
$a=e^{2\pi i u}$, the generalized Schur character
\eqref{e:generalized-character} takes the form
\begin{equation}
    \label{eq:hyper-character}
    \chi_{\mathrm{hyp}}(q,\alpha;a)
    =q^{\alpha/24}\sindex_{\mathrm{hyp}}(q,\alpha;a)
    =\left(
        \frac{\eta(\tau)}{\vartheta_4(u|\tau)}
    \right)^\alpha.
\end{equation}
The generalized Schur index admits an expansion in
half-integral powers of $q$,
\begin{equation}
    \label{eq:hyper-series}
    \sindex_{\mathrm{hyp}}(q,\alpha;a)
    =1+\alpha(a+a^{-1})q^{1/2}
    +\left(
        \frac{\alpha(\alpha+1)}{2}(a^2+a^{-2})
        +\alpha^2
    \right)q+O(q^{3/2}).
\end{equation}
This is reflected in the modular properties of the character.
In particular, the theta characteristic is preserved under
$T^2$ rather than $T$, and its stabilizer in
$\mathrm{SL}(2,\mathbb Z)$ is $\Gamma^0(2)$.

The unflavored character satisfies the first-order twisted
MLDE
\begin{equation}
    \left[D_q^{(1)}-\alpha\emtwo(1)\right]
    \chi_{\mathrm{hyp}}(q,\alpha;1)=0.
\end{equation}
To construct its flavored extension, we consider the
following weight-two ansatz,
\begin{equation}
    \label{eq:hyper-ansatz}
    \begin{aligned}
        \calD_\alpha
        &=D_q^{(1)}-\alpha\emtwo(1)
        +A(\alpha)\left[\emtwo(a)-\emtwo(1)\right]\\
        &\quad+B(\alpha)\emone(a)^2
        +C(\alpha)\emone(a)D_a.
    \end{aligned}
\end{equation}
Each term is invariant under the Weyl reflection
$a\to a^{-1}$, and the ansatz reproduces the unflavored
MLDE by construction, since $\emone(1)=0$.

Using the expansions
\begin{align*}
    \emone(a)
    &=(a^{-1}-a)q^{1/2}+O(q),\\
    \emtwo(a)
    &=\frac{1}{24}
    +\frac{1}{2}(a+a^{-1})q^{1/2}
    +\frac{1}{2}(a^2+a^{-2})q+O(q^{3/2}),
\end{align*}
and matching the coefficients of $q^{1/2}$ and $q$ in
$\calD_\alpha\chi_{\mathrm{hyp}}=0$, after removing the
vacuum prefactor, we obtain
\begin{equation}
    A(\alpha)=-\alpha,\qquad
    B(\alpha)=\alpha C(\alpha).
\end{equation}
Choosing $C(\alpha)=0$ gives the particularly simple FMLDE
\begin{equation}
    \label{eq:hyper-fmlde}
    \calD_{\mathrm{hyp}}^{(\alpha)}
    \chi_{\mathrm{hyp}}=0,
    \qquad
    \calD_{\mathrm{hyp}}^{(\alpha)}
    =D_q^{(1)}-\alpha\emtwo(a).
\end{equation}
As anticipated, the order of the differential equation
is independent of $\alpha$.

Notice that the matching procedure leaves one coefficient
undetermined. Indeed, the most general operator within
the ansatz \eqref{eq:hyper-ansatz} takes the form
\begin{equation}
    \calD_\alpha
    =\calD_{\mathrm{hyp}}^{(\alpha)}
    +C(\alpha)\emone(a)\calH_1^{(\alpha)},
    \qquad
    \calH_1^{(\alpha)}=D_a+\alpha\emone(a).
\end{equation}
This ambiguity is explained by the existence of an
additional differential equation,
\begin{equation}
    \label{eq:hyper-flavor-equation}
    \calH_1^{(\alpha)}\chi_{\mathrm{hyp}}=0.
\end{equation}
In this example, both equations can be verified to all
orders by direct differentiation of
\eqref{eq:hyper-character}. At $\alpha=1$, they reproduce
the familiar flavored differential equations of the free
hypermultiplet \cite{Zheng:2022zkm}.

We now turn to the modular properties of the flavored
character. In the presence of flavor fugacities, the
modular transformation discussed in \seref{s:modularity}
acquires an additional flavor-dependent exponential factor.
In additive variables $(\tau,u)$, \eqref{eq:hyper-character} gives
\begin{equation}
    \label{eq:hyper-character-modular}
    \chi_{\mathrm{hyp}}\left(
        \frac{\fka\tau+\fkb}{\fkc\tau+\fkd},
        \alpha;\frac{u}{\fkc\tau+\fkd}
    \right)
    =\xi_\gamma(\alpha)
    e^{-\frac{\pi i\alpha \fkc u^2}{\fkc\tau+\fkd}}
    \chi_{\mathrm{hyp}}(\tau,\alpha;u),
\end{equation}
where
$\gamma=\left(\begin{smallmatrix}\fka&\fkb\\\fkc&\fkd
\end{smallmatrix}\right)\in\Gamma^0(2)$
and $\xi_\gamma(\alpha)$ is a multiplier independent
of $\tau$ and $u$.

Motivated by \eqref{eq:hyper-character-modular}, we define
the following action on functions,
\begin{equation}
    (\gamma_\alpha f)(\tau,u)
    :=e^{\frac{\pi i\alpha \fkc u^2}{\fkc\tau+\fkd}}
    f\left(
        \frac{\fka\tau+\fkb}{\fkc\tau+\fkd},
        \frac{u}{\fkc\tau+\fkd}
    \right).
\end{equation}
The induced action on differential operators is given by
$\gamma_\alpha[\calL]
=\gamma_\alpha\circ\calL\circ\gamma_\alpha^{-1}$.
Using the modular transformation properties of the twisted
Eisenstein series, we find
\begin{equation}
    \label{eq:hyper-modular-orbit}
    \begin{aligned}
        \gamma_\alpha[\calD_{\mathrm{hyp}}^{(\alpha)}]
        &=(\fkc\tau+\fkd)^2\calD_{\mathrm{hyp}}^{(\alpha)}
        +\fkc u(\fkc\tau+\fkd)\calH_1^{(\alpha)},\\
        \gamma_\alpha[\calH_1^{(\alpha)}]
        &=(\fkc\tau+\fkd)\calH_1^{(\alpha)}.
    \end{aligned}
\end{equation}
Thus, the same weight-one operator responsible for the
ambiguity in our ansatz appears in the modular transformation
of the weight-two operator.

Finally, this example illustrates an important distinction
between ordinary and flavored MLDEs. The general local
solution of \eqref{eq:hyper-fmlde} is
\begin{equation}
    f(q;a)=g(a)\chi_{\mathrm{hyp}}(q,\alpha;a),
\end{equation}
where $g(a)$ is an arbitrary function of the flavor
fugacity. Imposing \eqref{eq:hyper-flavor-equation}
further requires $D_ag(a)=0$. Consequently, while the
individual FMLDE admits an infinite-dimensional solution
space, the common local solution space of the modularly
generated system is one-dimensional.

As we shall see in the interacting examples below, the
dimension of this common solution space need not coincide
with the order of the FMLDE in $q$.

\subsection{\texorpdfstring{$\SU(2)$ SQCD with $N_f=4$}{SU(2) SQCD with Nf = 4}}

We begin with $\SU(2)$ SQCD with four fundamental hypermultiplets,
whose flavor symmetry is $\SO(8)$. Specializing equation \eqref{e:gsi} to
this theory, we obtain the fully flavored generalized Schur index
\begin{equation}
    \label{eq:rank-one_GSI}
    \begin{aligned}
        \sindex_{\SU(2)}(q,\alpha;\bba)
        &= \frac{(q;q)_\infty^{2(1-\alpha)}}{\mathtt N(\alpha)}
        \oint \frac{dz}{2\pi i z}\,\Delta(z)^\alpha \\
        &\quad \times \operatorname{PE}\left[
        -\frac{2\alpha q}{1-q}\chi_{\mathbf 3}^{\SU(2)}(z)
        +\frac{\alpha\sqrt{q}}{1-q}
        \chi_{\mathbf 2}^{\SU(2)}(z)
        \chi_{\mathbf 8_v}^{\SO(8)}(\bba)
        \right],
    \end{aligned}
\end{equation}
where $z$ is the gauge fugacity and $\bba=(a_1,a_2,a_3,a_4)$
denotes the four independent flavor fugacities. Our character
conventions are
\begin{equation}
    \chi_{\mathbf 2}^{\SU(2)}(z)=z+z^{-1},
    \qquad
    \chi_{\mathbf 3}^{\SU(2)}(z)=z^2+1+z^{-2},
    \qquad
    \chi_{\mathbf 8_v}^{\SO(8)}(\bba)
    =\sum_{i=1}^4(a_i+a_i^{-1}).
\end{equation}
The Haar measure factor and the normalization are given by
\begin{equation}
    \Delta(z)=\frac{1}{2}(1-z^2)(1-z^{-2}),
    \qquad
    \mathtt N(\alpha)
    =\oint\frac{dz}{2\pi i z}\,\Delta(z)^\alpha
    =\frac{\Gamma(1+2\alpha)}
    {2^\alpha\Gamma(1+\alpha)^2}.
\end{equation}
The integral converges for $\operatorname{Re}(\alpha)>-1/2$,
and we understand the index elsewhere by analytic continuation.

Following our conventions, we define the corresponding generalized
Schur character by
\begin{equation}
    \label{eq:su2-generalized-character}
    \chi_{\SU(2)}(q,\alpha;\bba)
    =q^{-\frac{c_{2d}(\alpha)}{24}}
    \sindex_{\SU(2)}(q,\alpha;\bba),
    \qquad
    c_{2d}(\alpha)=-2(1+6\alpha).
\end{equation}
At $\alpha=1$, we recover the central charge of the associated
chiral algebra $\widehat{\mathfrak{so}}(8)_{-2}$.

Before considering the fully flavored index, it is instructive
to restrict to a single flavor fugacity. This simpler example
already illustrates several features of the FMLDEs, including
their modular transformation properties and the structure of
their solution space.

\subsubsection{\texorpdfstring{$\su(2)$ flavor refinement}{su(2) flavor refinement}}

Among the various embeddings of $\SU(2)\subset\SO(8)$, we
consider the diagonal embedding corresponding to the
specialization
\begin{equation}
    (a_1,a_2,a_3,a_4)=(a,a,a,a),
\end{equation}
under which the vector representation of $\SO(8)$ decomposes
into four copies of the fundamental representation of $\SU(2)$.
This choice is particularly useful since, at $\alpha=1/3$,
the resulting index reproduces the flavored Schur index of
the $(A_1,A_3)$ Argyres--Douglas theory.

Denoting the resulting generalized Schur index by
$\sindex_{\SU(2)}(q,\alpha;a)$, we find
\begin{equation}
    \label{eq:su2-refined-series}
    \begin{aligned}
        \sindex_{\SU(2)}(q,\alpha;a)
        &=1+\frac{q}{1+\alpha}
        \Bigl(
        12\alpha^2(a^2+a^{-2})
        +36\alpha^2-2\alpha-2
        \Bigr)\\
        &\quad+\frac{q^2}{(1+\alpha)(2+\alpha)}
        \Bigl(
        6\alpha^2(3\alpha+1)(4\alpha+1)
        (a^4+a^{-4})\\
        &\qquad
        +24\alpha^3(18\alpha+1)(a^2+a^{-2})\\
        &\qquad
        +792\alpha^4+18\alpha^3
        +17\alpha^2-3\alpha-2
        \Bigr)+O(q^3).
    \end{aligned}
\end{equation}
We find that the corresponding generalized Schur character
satisfies the following FMLDE,
\begin{equation}
    \label{e:su(2)gauge-mlde}
    \calD_{\su(2)}\,\chi_{\SU(2)}(q,\alpha;a)=0,
\end{equation}
where
\begin{equation}
    \label{eq:su2-L4}
    \calD_{\su(2)}
    =D_q^{(2)}
    +6\alpha\epthree(a^2)D_a
    -72\alpha^2\epfour(a^2)
    +(5-108\alpha^2)\efour.
\end{equation}
Since this equation involves derivatives with respect to both
$q$ and $a$, its order in $q$ alone does not determine the
dimension of the solution space.

As in the free hypermultiplet example, we incorporate the
flavor-dependent automorphy factor into the modular
$S$-transformation,
\begin{equation}
    (S_\alpha f)(\tau,u)
    :=e^{\frac{8\pi i\alpha u^2}{\tau}}
    f\left(-\frac{1}{\tau},\frac{u}{\tau}\right).
\end{equation}
Under conjugation by $S_\alpha$, the derivatives transform as
\begin{equation}
    \label{eq:su2-S-action}
    S_\alpha[D_q]
    =\tau^2D_q+\tau uD_a-4\alpha u^2,
    \qquad
    S_\alpha[D_a]
    =\tau D_a-8\alpha u.
\end{equation}

Using these relations together with the modular transformation
properties of the Eisenstein series, we find
\begin{equation}
    \label{eq:su2-S-orbit}
    \begin{aligned}
        S_\alpha[\calD_{\su(2)}]
        &=\tau^4\calD_{\su(2)}
        +2\tau^3u\,\mathcal H_3
        -\tau^2u^2\,\mathcal H_2,\\
        S_\alpha[\mathcal H_3]
        &=\tau^3\mathcal H_3
        -\tau^2u\,\mathcal H_2,\\
        S_\alpha[\mathcal H_2]
        &=\tau^2\mathcal H_2,
    \end{aligned}
\end{equation}
where the weight-three and weight-two differential operators
are given by
\begin{align}
    \label{eq:su2-H3}
    \mathcal H_3
    &=\left[\partial_1-6\alpha \eptwo(a^2)\right]D_a
    +48\alpha^2\epthree(a^2),\\
    \label{eq:su2-H2}
    \mathcal H_2
    &=8\alpha\partial_1-D_a^2
    -12\alpha \epone(a^2)D_a
    +48\alpha^2\eptwo(a^2).
\end{align}
We find that the generalized Schur character is annihilated
by all three differential operators,
\begin{equation}
    \label{eq:su2-fmlde-system}
    \calD_{\su(2)}\chi_{\SU(2)}
    =\mathcal H_3\chi_{\SU(2)}
    =\mathcal H_2\chi_{\SU(2)}=0.
\end{equation}
It follows from \eqref{eq:su2-S-orbit} that the common
solution space of this system is preserved under $S_\alpha$.

To characterize these solutions, we consider, for generic
$\alpha$, a Frobenius expansion around $q=0$,
\begin{equation}
    \chi(q;a)=q^\rho\sum_{n=0}^{\infty}q^n f_n(a).
\end{equation}
Since $\epthree(a^2)=O(q)$ and
$\epfour(a^2)=1/720+O(q)$, \eqref{eq:su2-L4} gives
the same indicial exponents as in the unflavored case,
\begin{equation}
    \rho_\pm=\frac{1}{12}\pm\frac{\alpha}{2}.
\end{equation}
However, the leading coefficient $f_0(a)$ is itself a
function of the flavor fugacity. At leading order,
\eqref{eq:su2-H3} gives $(\rho-\rho_-)D_a f_0=0$.

For $\rho=\rho_+$, $f_0$ is constant and setting $f_0=1$
gives the generalized Schur character. For $\rho=\rho_-$,
\eqref{eq:su2-H2} reduces at leading order to
\begin{equation}
    \label{eq:su2-leading-flavor}
    \left[
        D_a^2+6\alpha\frac{a^2+1}{a^2-1}D_a
        +8\alpha^2
    \right]f_0(a)=0.
\end{equation}
This equation can be brought to hypergeometric form by
setting $x=1-a^2$ and $f_0(a)=a^{2\alpha}y(x)$. We obtain
\begin{equation}
    x(1-x)y''(x)
    +\bigl[6\alpha-(5\alpha+1)x\bigr]y'(x)
    -6\alpha^2y(x)=0.
\end{equation}
It is convenient to choose a basis of solutions adapted
to the unflavored limit $a\to1$. To this end, we define
\begin{align}
    F_1(a)
    &=a^{2\alpha}\,{}_2F_1
    (2\alpha,3\alpha;6\alpha;1-a^2),\\
    F_2(a)
    &=a^{2\alpha}(1-a^2)^{1-6\alpha}\,{}_2F_1
    (1-3\alpha,1-4\alpha;2-6\alpha;1-a^2).
\end{align}
For generic $\alpha$, the leading coefficient $f_0(a)$
uniquely determines all higher coefficients through
\eqref{eq:su2-L4}, since the coefficient multiplying
$f_n(a)$ at order $q^{\rho+n}$ is
$(\rho+n-\rho_+)(\rho+n-\rho_-)$,
which is nonzero for $n\geq1$.

We thus obtain three independent solutions. The first
is the generalized Schur character,
\begin{equation}
    \begin{aligned}
        \chi_+(q;a)
        &=q^{\rho_+}\sindex_{\SU(2)}(q,\alpha;a)\\
        &=q^{\rho_+}\left(
        1+\frac{12\alpha^2(a^2+a^{-2}+3)-2\alpha-2}
        {1+\alpha}q+O(q^2)
        \right),
    \end{aligned}
\end{equation}
whose expansion is given in \eqref{eq:su2-refined-series}.
The remaining two solutions take the form
\begin{equation}
    \label{eq:su2-nonvacuum-solutions}
    \begin{aligned}
        \chi_-^{(i)}(q;a)
        &=q^{\rho_-}\Bigg(
        F_i(a)
        +\frac{q}{1-\alpha}
        \Bigl(
        \bigl(12\alpha^2(s+3)+2\alpha-2\bigr)F_i(a)
        +3\alpha d\,D_a F_i(a)
        \Bigr)\\
        &\qquad
        +\frac{q^2}{(1-\alpha)(2-\alpha)}
        \Bigl(
        P_\alpha(s)F_i(a)
        +Q_\alpha(s)d\,D_a F_i(a)
        \Bigr)
        +O(q^3)\Bigg),
    \end{aligned}
\end{equation}
where $i=1,2$, $s=a^2+a^{-2}$, $d=a^2-a^{-2}$, and
\begin{align}
    P_\alpha(s)
    &=6\alpha^2(2\alpha+1)(3\alpha+1)s^2
    +24\alpha^3(18\alpha-1)s
    \nonumber\\
    &\quad
    +792\alpha^4-222\alpha^3
    +5\alpha^2+3\alpha-2,\\
    Q_\alpha(s)
    &=\frac{3\alpha}{2}(3\alpha+1)
    \Bigl((2\alpha+1)s+4(3\alpha-1)\Bigr).
\end{align}
Here we have used \eqref{eq:su2-leading-flavor} to
eliminate higher-order flavor derivatives. In particular,
at each order in $q$, the coefficients of the two solutions
can be expressed as linear combinations of $F_i(a)$ and
$D_a F_i(a)$ with rational functions of $a$ and $\alpha$
as coefficients.

\paragraph{Unflavored limit.}

The first two solutions are regular at $a=1$ and satisfy
\begin{align}
    \lim_{a\to1}\chi_+(q;a)
    &=\chi_\alpha(q)
    =q^{\rho_+}\left(
        1+\frac{60\alpha^2-2\alpha-2}{1+\alpha}q
        +O(q^2)
    \right),\\
    \lim_{a\to1}\chi_-^{(1)}(q;a)
    &=\chi_{-\alpha}(q)
    =q^{\rho_-}\left(
        1+\frac{60\alpha^2+2\alpha-2}{1-\alpha}q
        +O(q^2)
    \right),
\end{align}
where $\chi_{\pm\alpha}(q)$ denote the two normalized
solutions of the unflavored MLDE.

On the other hand, as $a\to1$, the third solution behaves as
\begin{equation}
    \label{eq:diagonal-branch-limit}
    \begin{aligned}
        \chi_-^{(2)}(q;a)
        &\sim (1-a^2)^{1-6\alpha}\eta(\tau)^{2-12\alpha}\\
        &=(1-a^2)^{1-6\alpha}q^{\rho_-}
        \Bigl[
        1+2(6\alpha-1)q
        +(6\alpha-1)(12\alpha+1)q^2
        +O(q^3)
        \Bigr].
    \end{aligned}
\end{equation}
It therefore vanishes for $\operatorname{Re}(\alpha)<1/6$
and diverges for $\operatorname{Re}(\alpha)>1/6$.
Thus, for generic $\alpha$, the finite unflavored limits
span a two-dimensional space.

\subsubsection{\texorpdfstring{$\so(8)$ flavor refinement}{so(8) flavor refinement}}
\label{s:su(2)gauge-so(8)flavor}

We now return to the fully flavored generalized Schur index,
retaining all four independent flavor fugacities.
By Weyl invariance, the coefficients of its $q$-expansion
can be expressed compactly in terms of the orbit sums
\begin{equation}
    m_\lambda(\bba)
    =\sum_{\mu\in W(D_4)\cdot\lambda}\bba^\mu,
    \qquad
    \bba^\mu=\prod_{i=1}^4a_i^{\mu_i},
\end{equation}
where the sum runs over the distinct weights in the Weyl
orbit of $\lambda=(\lambda_1,\ldots,\lambda_4)$.
The Weyl group $W(D_4)$ acts by permutations and an even
number of sign changes. Suppressing the $\bba$-dependence
of the orbit sums, we find
\begin{equation}
    \label{eq:index-su2gauge-so8flavor}
    \begin{aligned}
        \sindex_{\SU(2)}(q,\alpha;\bba)
        &=1+\frac{q}{\alpha+1}
        \Bigl[
        2\alpha^2m_{1100}
        +2(2\alpha-1)(3\alpha+1)
        \Bigr]\\
        &\quad+\frac{q^2}{(\alpha+1)(\alpha+2)}
        \Bigl[
        120\alpha^4-18\alpha^3+5\alpha^2-3\alpha-2\\
        &\qquad
        +4\alpha^3(10\alpha-1)m_{1100}\\
        &\qquad
        +12\alpha^4
        \left(m_{2000}+m_{1111}+m_{111{-1}}\right)\\
        &\qquad
        +2\alpha^3(2\alpha+1)m_{2110}\\
        &\qquad
        +\alpha^2(2\alpha+1)(\alpha+1)m_{2200}
        \Bigr]+O(q^3).
    \end{aligned}
\end{equation}
We propose that the corresponding generalized Schur
character satisfies the following FMLDE,
\begin{equation}
    \calD_{\so(8)}\,\chi_{\SU(2)}(q,\alpha;\bba)=0,
\end{equation}
where
\begin{equation}
    \label{eq:so8-top-operator}
    \calD_{\so(8)}
    =D_q^{(2)}+(5-36\alpha^2)\efour
    +\alpha\sum_{\beta\in\Delta_{D_4}}
    \epthree(\bba^\beta)D_\beta
    -6\alpha^2\sum_{\beta\in\Delta_{D_4}}
    \epfour(\bba^\beta).
\end{equation}
Here, $\Delta_{D_4}$ denotes the root system of $\so(8)$,
and $D_\beta$ is the directional flavor derivative
\begin{equation}
    D_\beta=\sum_{i=1}^4\beta_iD_{a_i},
    \qquad D_{a_i}=a_i\frac{\partial}{\partial a_i},
\end{equation}
in the conventions of \apref{a:notations}.
As a consistency check, the specialization
$a_1=a_2=a_3=a_4=a$ reproduces the FMLDE
\eqref{e:su(2)gauge-mlde} for the diagonal $\SU(2)$
refinement.

\subsubsection{Specializations to Argyres--Douglas theories}

The generalized Schur indices of the rank-one Argyres--Douglas
theories $(A_1,A_2)$, $(A_1,A_3)$ and $(A_1,D_4)$ can be
obtained by suitable specializations of the generalized Schur
parameter and the flavor fugacities of $\SU(2)$ SQCD with
four fundamental hypermultiplets \cite{Deb:2025ypl,Deb:2025ddc}. More precisely, we have
\begin{align}
    \sindex_{(A_1,A_2)}(q,\alpha)
    &=\sindex_{\SU(2)}
    \left(q,\frac{\alpha}{5};1,1,1,1\right),\\
    \sindex_{(A_1,A_3)}(q,\alpha;a)
    &=\sindex_{\SU(2)}
    \left(q,\frac{\alpha}{3};a,a,a,a\right),\\
    \sindex_{(A_1,D_4)}(q,\alpha;a,b)
    &=\sindex_{\SU(2)}
    \left(q,\frac{\alpha}{2};a,b,b,b\right).
\end{align}
At $\alpha=1$, these specializations reproduce the ordinary
Schur indices of the corresponding Argyres--Douglas theories.
For generic $\alpha$, the resulting generalized Schur
characters inherit differential equations from the parent
theory.

\paragraph{$(A_1,A_2)$ theory.}

The $(A_1,A_2)$ theory has no continuous flavor symmetry.
Its associated chiral algebra is the Lee--Yang minimal model
$\calM(2,5)$, with central charge
$c_{2d}=-22/5$~\cite{Cordova:2015nma,Xie:2016evu,Song:2017oew}.
Making the replacement $\alpha\to\alpha/5$ in the unflavored
MLDE of the parent theory, we obtain
\begin{equation}
    \label{e:a1a2mlde}
    \calD_{(A_1,A_2)}^{(\alpha)}
    =D_q^{(2)}
    +\left(5-\frac{36\alpha^2}{5}\right)\efour.
\end{equation}
At $\alpha=1$, this reduces to the familiar second-order
MLDE satisfied by the characters of the Lee--Yang minimal
model, with indicial exponents $\rho_+=11/60$ and
$\rho_-=-1/60$ \cite{Mathur:1988na,Beem:2017ooy}.

\paragraph{$(A_1,A_3)$ theory.}

The $(A_1,A_3)$ theory has $\SU(2)$ flavor symmetry, and
its associated chiral algebra is
$\widehat{\mathfrak{su}}(2)_{-4/3}$, with central charge
$c_{2d}=-6$~\cite{Buican:2015ina,Creutzig:2017qyf}. The relevant flavor
specialization is precisely
the diagonal $\SU(2)$ refinement considered above.
Making the replacement $\alpha\to\alpha/3$ in
\eqref{eq:su2-L4}, we obtain
\begin{equation}
    \label{e:a1a3-mlde}
    \calD_{(A_1,A_3)}^{(\alpha)}
    =D_q^{(2)}
    +2\alpha\epthree(a^2)D_a
    -8\alpha^2\epfour(a^2)
    +(5-12\alpha^2)\efour.
\end{equation}
The corresponding weight-three and weight-two operators
follow from the same specialization of \eqref{eq:su2-H3}
and \eqref{eq:su2-H2}, respectively. In particular, the
analysis of the common solution space presented above
applies directly to this theory.

\paragraph{$(A_1,D_4)$ theory.}

The $(A_1,D_4)$ theory has $\SU(3)$ flavor symmetry,
and its associated chiral algebra is
$\widehat{\mathfrak{su}}(3)_{-3/2}$, with central charge
$c_{2d}=-8$~\cite{Buican:2015ina,Creutzig:2017qyf}.
Specializing the flavor fugacities to $\bba=(a,b,b,b)$
and rescaling $\alpha\to\alpha/2$ in
\eqref{eq:so8-top-operator}, we obtain the weight-four
differential operator
\begin{equation}
    \label{e:a1d4-mlde}
    \begin{aligned}
        \calD_{(A_1,D_4)}^{(\alpha)}
        &=D_q^{(2)}+(5-18\alpha^2)\efour
        +3\alpha\left[
        \epthree(ab)+\epthree(a/b)
        \right]D_a\\
        &\quad+\alpha\left[
        \epthree(ab)-\epthree(a/b)+2\epthree(b^2)
        \right]D_b\\
        &\quad-9\alpha^2\left[
        \epfour(ab)+\epfour(a/b)+\epfour(b^2)
        \right].
    \end{aligned}
\end{equation}
In our conventions, the monomials $ab$, $a/b$ and $b^2$
correspond to the three positive roots of $\su(3)$.
The modular $S$-transformation of \eqref{e:a1d4-mlde}
generates two additional weight-three and three weight-two
differential operators, in agreement with the counting
for $\widehat{\mathfrak{su}}(3)_{-3/2}$ at $\alpha=1$
discussed in \cite{Pan:2023jjw}.

\subsection{\texorpdfstring{$\calN=4$ $\SU(2)$ SYM}{N = 4 SU(2) SYM}}

For $\calN=4$ $\SU(2)$ SYM, we have $c_{2d}=-9$.
In terms of the $\SU(2)$ flavor fugacity $a=e^{2\pi i u}$,
the Schur character takes the form~\cite{Pan:2021mrw,HatsudaOkazaki}
\begin{equation}
    \chi_{\calN=4}(q;a)=q^{3/8}\sindex_{\calN=4}(q;a)
    =\frac{1}{2\pi}\frac{\vartheta_4'(u|\tau)}{\vartheta_1(2u|\tau)},
\end{equation}
where the prime denotes differentiation with respect to $u$ at fixed
$\tau$. Expanding the index gives
\begin{equation}
    \sindex_{\calN=4}(q;a)
    = 1 + (a^2+1+a^{-2})\,q
        - 2(a+a^{-1})\,q^{3/2} + (a^2+1+a^{-2})^2\,q^2
        + O(q^{5/2}).
\end{equation}
The unflavored character satisfies the twisted MLDE~\cite{Beem:2017ooy}
\begin{equation}
    \label{e:n4sym-mlde}
    \left[ D^{(2)}_q -2 \emtwo(1) D^{(1)}_q
    - 18 \efour + 18 \emfour(1) \right]
    \chi_{\calN=4}(q;1) = 0.
\end{equation}
Its indicial exponents are $3/8$ and $-1/8$, corresponding to
weights $0$ and $-1/2$. The $S$-conjugate operator
\begin{equation}
    D^{(2)}_q -2 \eptwo(-1) D^{(1)}_q
    - 18 \efour + 18 \epfour(-1)
\end{equation}
has a double indicial root at zero, corresponding to weight $-3/8$.

We now turn to the generalized Schur index. Specializing
\eqref{e:gsi} to $\calN=4$ $\SU(2)$ SYM, we obtain
\begin{equation}
    \label{eq:N4-GSI}
    \sindex_{\calN=4}(q,\alpha;a)
    =\frac{(q;q)_\infty^{2(1-\alpha)}}{\mathtt N(\alpha)}
    \oint\frac{dz}{2\pi i z}\,\Delta(z)^\alpha\operatorname{PE}\left[
    \frac{\alpha}{1-q}
    \left(
    \sqrt{q}\,\chi_{\mathbf 2}^{\SU(2)}(a)-2q
    \right)\chi_{\mathbf 3}^{\SU(2)}(z)
    \right],
\end{equation}
where $\Delta(z)$ and $\mathtt N(\alpha)$ are the same as
in the preceding example. The corresponding generalized
Schur character is defined by
\begin{equation}
    \chi_{\calN=4}(q,\alpha;a)
    =q^{\frac{2+7\alpha}{24}}
    \sindex_{\calN=4}(q,\alpha;a).
\end{equation}
The first few terms of the $q$-series expansion of the
generalized Schur index are
\begin{equation}
    \sindex_{\calN=4}(q,\alpha;a)
    = 1 + c_{1/2}\,q^{1/2} + c_1\,q
    + c_{3/2}\,q^{3/2} + O(q^2),
\end{equation}
where
\begin{align*}
    c_{1/2}
    &= \frac{\alpha(1-\alpha)}{\alpha+1}
        \bigl(a+a^{-1}\bigr), \\[4pt]
    c_1
    &= \frac{\alpha^4+3\alpha^3+12\alpha^2-6\alpha-4}
        {(\alpha+1)(\alpha+2)} \\
    &\quad
        + \frac{\alpha(\alpha^3+2\alpha^2+7\alpha+2)}
        {2(\alpha+1)(\alpha+2)}
        \bigl(a^2+a^{-2}\bigr), \\[4pt]
    c_{3/2}
    &= -\frac{\alpha(\alpha^5+11\alpha^4+43\alpha^3-11\alpha^2+40\alpha+12)}
        {2(\alpha+1)(\alpha+2)(\alpha+3)}
        \bigl(a+a^{-1}\bigr) \\
    &\quad
        + \frac{\alpha(1-\alpha)(\alpha^3+9\alpha^2+32\alpha+12)}
        {6(\alpha+2)(\alpha+3)}
        \bigl(a^3+a^{-3}\bigr).
\end{align*}
To generalize the unflavored MLDE \eqref{e:n4sym-mlde} to
arbitrary $\alpha$, we consider the ansatz
\begin{equation}
    \label{e:mlde-sym}
    \calD_{\calN=4,\mathrm{unfl}}^{(\alpha)}
    =D^{(2)}_q + A(\alpha) \emtwo(1) D^{(1)}_q
    + B(\alpha) \efour + C(\alpha) \emfour(1).
\end{equation}
Matching the series gives
\begin{equation}
    A(\alpha)=-2\alpha, \qquad
    B(\alpha)=5-2\alpha-21\alpha^2, \qquad
    C(\alpha)=2\alpha(13\alpha-4).
\end{equation}
At $\alpha=1$, the flavored differential operator is
given by~\cite{Zheng:2022zkm}
\begin{equation}
    \label{e:sym-fmlde-schurpoint}
    \begin{aligned}
        \calD_{\calN=4}^{(1)}
        &=D^{(2)}_q -2 \emtwo(a) D^{(1)}_q
        -4 \emthree(a) D_a + 2 \epthree(a^2) D_a\\
        &\quad -9 \efour + 18 \emfour(a) - 9 \epfour(a^2).
    \end{aligned}
\end{equation}
It annihilates the flavored Schur character,
\begin{equation}
    \calD_{\calN=4}^{(1)}\chi_{\calN=4}(q;a)=0.
\end{equation}
Upon setting $a=1$, this equation reduces to the unflavored
MLDE \eqref{e:n4sym-mlde}.

Following the general prescription described above, we
consider a weight-four ansatz of the form
\eqref{eq:general-fmlde-ansatz}. By matching the
$q$-expansion, we propose the following differential operator annihilating
the generalized Schur character,
\begin{equation}
    \label{e:sym-fmlde-generalized}
    \begin{aligned}
        \calD_{\calN=4}^{(\alpha)}
        &=D^{(2)}_q +(5+\alpha-15\alpha^2)\efour
        -2\alpha\emtwo(a)D^{(1)}_q\\
        &\quad -4\alpha\emthree(a)D_a
        +2\alpha\epthree(a^2)D_a\\
        &\quad +(24\alpha^2-6\alpha)\emfour(a)
        -9\alpha^2\epfour(a^2)
        +\alpha(\alpha-1)\bigl(\emtwo(a)\bigr)^2.
    \end{aligned}
\end{equation}
Using the identities
\begin{equation}
    \emtwo(1)^2=3\efour+2\emfour(1),
    \qquad
    \epfour(1)=\efour,
\end{equation}
we recover the unflavored operator \eqref{e:mlde-sym}
upon setting $a=1$.

\subsection{Higher-rank theories}
\label{s:higher-rank-fmlde}

Let us now consider two rank-two examples, namely
$\USp(4)$ and $\SU(3)$ SQCD, each with six fundamental
hypermultiplets. The corresponding unflavored MLDEs
are of order three and four, respectively
\cite{Deb:2025ddc}. As the order increases, the number
of terms allowed in the ansatz \eqref{eq:general-fmlde-ansatz}
grows rapidly, making it computationally expensive to
determine their coefficients from the $q$-expansion.
In both examples, we obtain the FMLDEs directly from
the gauge integral using theta function identities and
integration by parts. The key observation is that flavor
derivatives can be used to cancel poles introduced by
$q$-derivatives of the integrand.\footnote{We used ChatGPT
to assist in identifying suitable differential identities
satisfied by the integrand and determining the coefficients
of the resulting operators.}
It would be interesting to develop a systematic
implementation of this approach for theories of
arbitrary rank.

Upon setting all flavor fugacities to one, the flavored
modular linear differential operators (FMLDOs) reduce to
the unflavored MLDOs obtained in \cite{Deb:2025ddc}.
In \seref{s:monodromy}, we use specializations of
these unflavored equations to study monodromy traces
of the $(A_1,A_4)$ and $(A_1,A_5)$ theories, respectively.

\paragraph{$\USp(4)$ SQCD.}
The third-order FMLDO annihilating the generalized
Schur character $\chi_{\USp(4)}(q,\alpha;\bba)$ is
\begin{equation}\label{eq:usp-operator-main}
\begin{aligned}
\calD_{\USp(4)}^{(\alpha)}={}&T_4T_2T_0
 +\Big((20-1680\alpha^2)\efour+4\alpha^2\Delta_2
 +(5\alpha-\tfrac32)\sum_iJ_i\Big)T_0\\
 &+(22400\alpha^3-11760\alpha^2+140)\esix\\
 &+\alpha\sum_i\big[(6\alpha-1)Q+4(2\alpha-1)X_i\big]J_i\\
 &+\alpha(40\alpha^2-10\alpha+1)\sum_iY_i^2
       -8\alpha^2(2\alpha-1)\Delta_3.
\end{aligned}
\end{equation}
Here we have introduced the modified modular derivative
\begin{equation}\label{eq:usp-K-main}
 T_w=\partial_w-\sum_i\left(R_iD_i+2\alpha R_i^2\right),
 \qquad R_i=\emone(a_i),
\end{equation}
and used the abbreviations
\begin{equation}
\begin{aligned}
 X_i&=R_i^2+2\emtwo(a_i),\qquad
 Y_i=D_iX_i,\qquad Q=\sum_i X_i,\\
 J_i&=Y_i(D_i+4\alpha R_i),\qquad
 \Delta_k=\sum_{i<j}(X_i-X_j)^2(X_i+X_j)^{k-2},
 \qquad k=2,3.
\end{aligned}
\end{equation}

\paragraph{$\SU(3)$ SQCD.}
For $\alpha\ne0$, the fourth-order FMLDO annihilating
the generalized Schur character $\chi_{\SU(3)}(q,\alpha;\bba)$ is
\begin{equation}\label{e:su3-fmldo-main}
\begin{aligned}
 \calD_{\SU(3)}^{(\alpha)}
  =\calS\Bigg(&\calQ\calH
 -\frac{\calR}{180\alpha^3}
 \big(2(6\alpha+1)\calU+(15\alpha+2)\calJ
 +2(9\alpha+1)\mathcal{V}\big)\\
 &+\left(\frac{B^2}{540\alpha^3}
       -\frac{\etwo+2(5\alpha+1)K}{5\alpha^2}\right)\calJ
 -\frac{\etwo+2K}{10\alpha^2}\mathcal{V}\Bigg)
 +3(K^2-5\efour)\calJ .
\end{aligned}
\end{equation}
Here $K=\emtwo(1)$ and
\begin{equation}
\begin{aligned}
 \calS&=\partial_6-4(3\alpha-2)K,\qquad
 \calR=\partial_2-12\alpha K,\\
 \calQ&=\partial_2\partial_4+60\alpha(3\alpha+2)\efour
             -12\alpha(15\alpha+4)K^2.
\end{aligned}
\end{equation}
To write the remaining operators, we introduce the
abbreviations
\begin{equation}
\begin{gathered}
 B=\sum_iD_i,\qquad P=\sum_iD_i^2,\qquad
 B_I=\sum_{i\in I}D_i,\\
 \calH=\frac{1}{6\alpha}\sum_i\calH_i,\qquad
 \calN_i=\alpha\calH-\calH_i,
\end{gathered}
\end{equation}
where $I=\{i,j,k\}$ runs over all triples of distinct
flavors. In this notation,
\begin{equation}
\begin{aligned}
 \mathcal{V}&=B\sum_I\calT_I,\\
 \calU&=(3\alpha+1)\sum_i(D_i^2-BD_i)\calN_i
           -\sum_I B_I\calT_I+2\alpha(P-B^2)\calH,\\
 \calJ&=-(6\alpha+1)\Big(\calU+2\alpha B\sum_iD_i\calN_i\Big)
 -(3\alpha+1)\mathcal{V}\\
 &\quad-10\alpha^2(B^2-18\alpha\etwo)\calH.
\end{aligned}
\end{equation}
The two basic differential operators entering these
expressions are
\begin{equation}\label{eq:su3-quadratic-main}
\begin{aligned}
 \calH_i={}&\alpha D_q-D_i^2+\tfrac13D_i B+2\alpha\etwo\\
 &-\alpha\sum_{j\ne i}\epone(a_i/a_j)(D_i-D_j)
   +3\alpha^2\sum_{j\ne i}\eptwo(a_i/a_j),
\end{aligned}
\end{equation}
and
\begin{equation}\label{eq:su3-triple-main}
 \calT_I=D_iD_jD_k
 +\alpha\sum_{\rm cyc}\frac{D_i\Phi_I}{\Phi_I}D_jD_k
 +\alpha^2\sum_{\rm cyc}\frac{D_iD_j\Phi_I}{\Phi_I}D_k
 +\alpha^3\frac{D_iD_jD_k\Phi_I}{\Phi_I},
\end{equation}
where
\begin{equation}
 \Phi_I=\vartheta_4(u_i+u_j+u_k)
 \prod_{\substack{r,s\in I\\r<s}}\vartheta_1(u_r-u_s),
 \qquad a_i=e^{2\pi i u_i}.
\end{equation}

\section{Monodromy traces and defect insertions}
\label{s:monodromy}

In the previous sections, we studied differential equations
satisfied by the generalized Schur partition function. We now
turn to other solutions of these differential equations and
explore their relation to the \emph{quantum monodromy operator}
$M(q)$ \cite{Cecotti:1992rm, Kontsevich:2008fj, Gaiotto:2010okc,
Cecotti:2009uf, Cecotti:2010fi}. The quantum monodromy is an
element of the quantum torus algebra constructed from the
spectrum of BPS particles on the Coulomb branch. Its traces
are invariant under wall crossing whenever well defined and are closely related to
the Schur index \cite{Cordova:2015nma, Cecotti:2015lab}
(see also \cite{Gaiotto:2011tf, Cordova:2016uwk,
Cordova:2017ohl, Cordova:2017mhb}).\footnote{
    For proposals to compute Macdonald indices using VOA filtrations,
traces of refined Kontsevich--Soibelman operators and
three-dimensional half-indices, see~\cite{Song:2016yfd},
\cite{Andrews:2025tko,Banerjee:2026wall} and~\cite{Kim:2025klh},
respectively.
}

Our motivation comes from a conjecture proposed in
\cite{Deb:2025ddc} (see also \cite{Chandra:2025qpv}),
relating the generalized Schur partition function to traces
of powers of the quantum monodromy operator. For the
Argyres--Douglas theories considered therein, the conjecture
takes the form
\begin{equation}
    \label{eq:monodromyWithoutDefect}
    \sindex(q,\alpha)=(q;q)_{\infty}^{2r} \Tr M(q)^{-\alpha},
\end{equation}
for $\alpha\in\bbZ_{\leq 1}$ with $\alpha>\alpha^*$, as in
\conref{conj:trace_monodromy}. Here $r$ denotes the Coulomb
branch rank. The two sides have been checked to agree order
by order in $q$ for several such values of $\alpha$
\cite{Deb:2025ddc}.

A natural question is whether the remaining solutions of the MLDE
admit a similar interpretation in terms of monodromy traces.
For theories with continuous flavor symmetries, one possibility
is to consider spectral flow, which amounts to shifting the flavor
fugacities by suitable powers of $q$, accompanied by an appropriate
overall prefactor. Another possibility is to introduce a surface
defect $\bbS$ and consider the corresponding quantum monodromy
operator $M_\bbS(q)$, as described in \seref{s:mscomputation}.
We will see that appropriately normalized traces of powers
of $M_\bbS(q)$ reproduce, to the orders computed, some of
the remaining solutions of the same MLDE. In several
examples, we can further identify these solutions with
characters or supercharacters of non-vacuum modules of
certain VOAs.

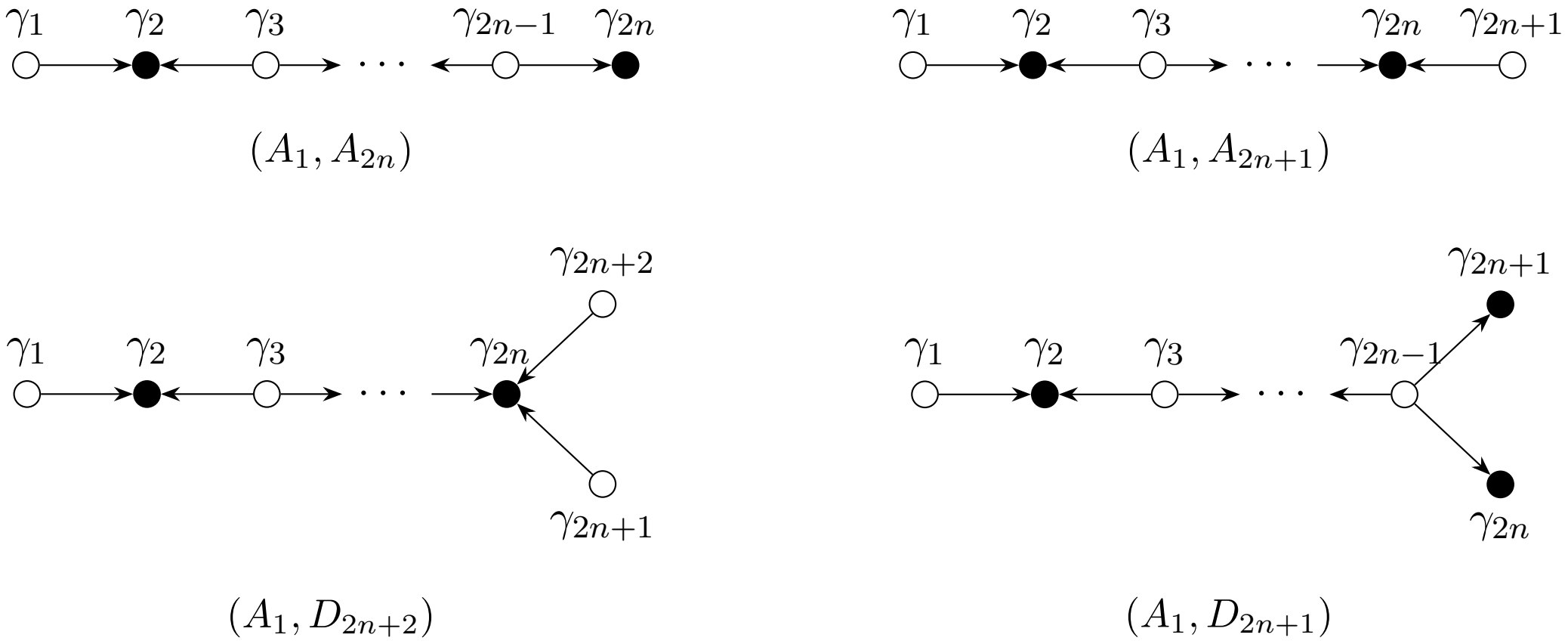
\begin{figure}[!t]
    \centering

    \tikzset{
        bpsnode/.style={
            circle,draw,inner sep=0pt,
            minimum size=6.5pt
        },
        bpssink/.style={
            bpsnode,fill=black
        },
        bpsarrow/.style={
            ->,>=Stealth,thin
        }
    }

    \newcommand{\quiverStart}{%
        \node[bpsnode] (g1) at (1,0) {};
        \node[bpssink] (g2) at (2,0) {};
        \node[bpsnode] (g3) at (3,0) {};
        \foreach \i in {1,2,3}{
            \node at (\i,0.35) {$\gamma_{\i}$};
        }
        \node (g4) at (4,0) {$\cdots$};
        \draw[bpsarrow] (g1) -- (g2);
        \draw[bpsarrow] (g3) -- (g2);
        \draw[bpsarrow] (g3) -- (g4);
    }

    \begin{minipage}{0.48\textwidth}
        \centering
        \begin{tikzpicture}[scale=1.05]
            \quiverStart
            \node[bpsnode] (g5) at (5,0) {};
            \node[bpssink] (g6) at (6,0) {};

            \node at (5,0.35) {$\gamma_{2n-1}$};
            \node at (6,0.35) {$\gamma_{2n}$};

            \draw[bpsarrow] (g5) -- (g4);
            \draw[bpsarrow] (g5) -- (g6);
        \end{tikzpicture}
        \par\smallskip{\small $(A_1,A_{2n})$}
    \end{minipage}
    \hfill
    \begin{minipage}{0.48\textwidth}
        \centering
        \begin{tikzpicture}[scale=1.05]
            \quiverStart
            \node[bpssink] (g5) at (5,0) {};
            \node[bpsnode] (g6) at (6,0) {};

            \node at (5,0.35) {$\gamma_{2n}$};
            \node at (6,0.35) {$\gamma_{2n+1}$};

            \draw[bpsarrow] (g4) -- (g5);
            \draw[bpsarrow] (g6) -- (g5);
        \end{tikzpicture}
        \par\smallskip{\small $(A_1,A_{2n+1})$}
    \end{minipage}

    \par\vspace{0.5cm}

    \begin{minipage}{0.48\textwidth}
        \centering
        \begin{tikzpicture}[scale=1.05]
            \quiverStart
            \node[bpssink] (g5) at (5,0) {};
            \node[bpsnode] (g6) at (5.8,0.75) {};
            \node[bpsnode] (g7) at (5.8,-0.75) {};

            \node at (4.95,0.35) {$\gamma_{2n}$};
            \node at (5.8,1.10) {$\gamma_{2n+2}$};
            \node at (5.8,-1.10) {$\gamma_{2n+1}$};

            \draw[bpsarrow] (g4) -- (g5);
            \draw[bpsarrow] (g6) -- (g5);
            \draw[bpsarrow] (g7) -- (g5);
        \end{tikzpicture}
        \par\smallskip{\small $(A_1,D_{2n+2})$}
    \end{minipage}
    \hfill
    \begin{minipage}{0.48\textwidth}
        \centering
        \begin{tikzpicture}[scale=1.05]
            \quiverStart
            \node[bpsnode] (g5) at (5,0) {};
            \node[bpssink] (g6) at (5.8,0.75) {};
            \node[bpssink] (g7) at (5.8,-0.75) {};

            \node at (4.90,0.35) {$\gamma_{2n-1}$};
            \node at (5.8,1.10) {$\gamma_{2n+1}$};
            \node at (5.8,-1.10) {$\gamma_{2n}$};

            \draw[bpsarrow] (g5) -- (g4);
            \draw[bpsarrow] (g5) -- (g6);
            \draw[bpsarrow] (g5) -- (g7);
        \end{tikzpicture}
        \par\smallskip{\small $(A_1,D_{2n+1})$}
    \end{minipage}

    \caption{BPS quivers of the $(A_1,A_n)$ and $(A_1,D_n)$
    Argyres--Douglas theories in the sink/source chamber,
    following \cite{Alim:2011ae,Cordova:2015nma}.
    Filled and empty circles denote sink and source nodes,
    respectively. An arrow from node $i$ to node $j$ corresponds
    to the Dirac pairing $\langle\gamma_i,\gamma_j\rangle=+1$.}
    \label{fig:bpsquivad}
\end{figure}

\subsection{Monodromy operator with surface defects}
\label{s:mscomputation}

In this section, we review the infrared construction of the
quantum monodromy matrix $M_\bbS(q)$ used below for the
canonical surface defect. We first describe the more general
setting of the conjectural infrared formula for the defect
Schur index \cite{Cordova:2017ohl,Cordova:2017mhb}.

Consider a 4d $\calN=2$ SCFT of Coulomb branch rank $r$
coupled to a half-BPS conformal surface defect $\bbS$ preserving
2d $\calN=(2,2)$ superconformal symmetry. Such a defect preserves
the following subalgebra of the 4d superconformal algebra,
\begin{equation}
    \SU(1,1|1) \times \SU(1,1|1) \times \mathrm{U}(1)_C
    \subset \SU(2,2|2).
\end{equation}
The first two factors constitute the global part of the 2d
$\calN=(2,2)$ superconformal algebra, while $\mathrm{U}(1)_C$ is the
commutant of its embedding into $\SU(2,2|2)$. From the
two-dimensional perspective, $\mathrm{U}(1)_C$ therefore acts as a
universal flavor symmetry of such surface defects.

At a generic point on the Coulomb branch, we assume that the
defect theory has $N$ massive vacua, labeled by $i=1,\ldots,N$.
In addition to the four-dimensional BPS particles, the coupled
system can contain BPS particles localized on the defect and
BPS solitons interpolating between distinct defect vacua.
Both types of defect excitations may carry four-dimensional
charges. For solitons between two given vacua, we measure
these charges relative to a reference soliton
\cite{Cordova:2017ohl}.

Let $\Gamma$ denote the
four-dimensional charge lattice equipped with the antisymmetric
Dirac pairing $\langle\cdot,\cdot\rangle$. We associate to each
charge $\gamma\in\Gamma$ a variable $X_\gamma$. These variables
generate the quantum-torus algebra with multiplication
law
\begin{equation}
    X_\gamma X_{\gamma'}
    =q^{\frac{1}{2}\langle\gamma,\gamma'\rangle}
    X_{\gamma+\gamma'},\qquad X_0=1.
\end{equation}
In particular, $X_\gamma$ and $X_{\gamma'}$ need not commute.
The flavor charge lattice $\Gamma_f$ is given by the radical
of the Dirac pairing, namely
\begin{equation}
    \Gamma_f=\left\{
    \gamma\in\Gamma\,\middle|\,
    \langle\gamma,\gamma'\rangle=0
    \quad\forall\,\gamma'\in\Gamma
    \right\}.
\end{equation}
The corresponding variables $X_{\gamma_f}$ are therefore
central and can be represented by monomials in the flavor
fugacities.

The refined BPS spectrum of the coupled system is encoded
in three families of indices, $\Omega_n(\gamma)$ for bulk
BPS particles, $\omega_i(\gamma,n)$ for BPS particles
supported in vacuum $i$, and $\mu_{ij}(\gamma,n)$ for
BPS solitons interpolating between vacua $i$ and $j$.

For bulk BPS particles, the indices $\Omega_n(\gamma)$
are the coefficients of the protected spin character,
\begin{equation}
    \Tr_{\mathcal{H}^{\mathrm{int}}_\gamma}
    \left[y^{2J_3}(-y)^{2R}\right]
    =\sum_{n\in\bbZ}\Omega_n(\gamma)y^n,
\end{equation}
where $J_3$ and $R$ are the Cartan generators of the massive
little group $\SU(2)_J$ and the $\SU(2)_R$ symmetry,
respectively, and $\mathcal{H}^{\mathrm{int}}_\gamma$
denotes the space of internal BPS states after factoring
out the universal center-of-mass multiplet. In particular,
a single BPS hypermultiplet contributes
$\Omega_n(\gamma)=\delta_{n,0}$.

For defect BPS particles and solitons, the integer $n$
instead denotes twice the $\mathrm{U}(1)_C$ charge. We follow
\cite{Cordova:2017ohl} for the definitions of these refined
indices and their associated wall-crossing factors.

The three types of BPS states give rise to wall-crossing
factors acting on the $N$-dimensional space of defect vacua,
with entries in a suitable completion of the quantum torus
algebra. Their matrix structure has a simple physical interpretation.
Bulk BPS particles of charge $\gamma$ contribute a factor
$K^{4d}_\gamma$ proportional to the identity, since their
spectrum is insensitive to the choice of defect vacuum.
BPS particles localized on the defect contribute a diagonal
factor $K^{2d}_\gamma$, since they preserve the vacuum but
their spectrum may depend on it. Finally, BPS solitons
interpolating between vacua $i$ and $j$ contribute a factor
$S_{ij;\gamma}$ with a nontrivial off-diagonal entry.

Denoting the elementary $N\times N$ matrices by $e_{ij}$,
these wall-crossing factors are explicitly given by
\begin{align}
    K^{4d}_\gamma
    &= \left[
    \prod_{n\in\bbZ}
    E_q\left((-1)^n q^{n/2}X_\gamma\right)^{
    (-1)^n\Omega_n(\gamma)}
    \right]\mathbf{1}_N,
    \\
    K^{2d}_\gamma
    &= \sum_{i=1}^N
    \left[
    \prod_{n\in\bbZ}
    \left(1-(-1)^n q^{n/2}X_\gamma\right)^{
    -\omega_i(\gamma,n)}
    \right]e_{ii},
    \\
    S_{ij;\gamma}
    &= \mathbf{1}_N -
    \sum_{n\in\bbZ}
    \mu_{ij}(\gamma,n)(-1)^n q^{n/2}
    X_\gamma e_{ij},\qquad i\ne j,
\end{align}
where $E_q(z)$ is the quantum dilogarithm,
\begin{equation}
    \label{e:quantum-dilogarithm}
    E_q(z)
    =\frac{1}{(-q^{1/2}z;q)_\infty}
    =\sum_{m\geq0}\frac{(-q^{1/2}z)^m}{(q;q)_m}.
\end{equation}

To assemble these factors into the quantum monodromy matrix,
it is convenient to introduce a collective notation for the
three types of wall-crossing factors,
\begin{equation}
    \mathcal{K}_a(q)=
    \begin{cases}
        K^{4d}_\gamma, & a=(4d,\gamma),\\[3pt]
        K^{2d}_\gamma, & a=(2d,\gamma),\\[3pt]
        S_{ij;\gamma}, & a=(ij,\gamma).
    \end{cases}
\end{equation}
Let $Z_a$ denote the central charge associated with the
factor $\mathcal{K}_a(q)$. The wall-crossing operator
associated with a half-plane of the central charge plane
is defined by the phase-ordered product
\begin{equation}
    \calS^{2d-4d}_{\vartheta,\vartheta+\pi}(q)
    =
    \prod_{\substack{a\\
    \arg Z_a\in[\vartheta,\vartheta+\pi)}}^{\curvearrowleft}
    \mathcal{K}_a(q).
\end{equation}
In $\calS^{2d-4d}_{\vartheta,\vartheta+\pi}(q)$ the factors are ordered
by increasing phase from left to right.
Bulk and defect BPS particles of the same
charge lie on the same BPS ray, but their relative ordering
is immaterial since the corresponding factors commute.

The operator entering the conjectural infrared formula for
the defect Schur index is obtained by multiplying
the wall-crossing operators associated with two complementary
half-planes,
\begin{equation}
    \calO_\bbS(q):=
    \calS^{2d-4d}_{\vartheta,\vartheta+\pi}(q)
    \calS^{2d-4d}_{\vartheta+\pi,\vartheta+2\pi}(q).
\end{equation}
The second factor accounts for the corresponding antiparticles
and solitons interpolating in the reverse direction. In our
conventions, the 2d--4d quantum monodromy matrix is defined as
\begin{equation}
    \label{e:monodromy-operator}
    M_\bbS(q):=\calO_\bbS(q)^{-1}.
\end{equation}
In the absence of a surface defect, this reduces to the bulk
quantum monodromy operator $M(q)$ appearing in
\eqref{eq:monodromyWithoutDefect}.

We treat the expression for $\calO_\bbS(q)$
as a prescription for computing traces, since the product
itself need not exist as a formal series
\cite{Cordova:2017ohl}.
In practice, $M_\bbS(q)$ is obtained by reversing the order
of the wall-crossing factors and inverting each factor
individually. We use the identities
\begin{align}
    E_q(z)^{-1}
    &=\sum_{m\geq0}\frac{q^{m^2/2}z^m}{(q;q)_m},
    \\
    E_q(qz)
    &=(1+q^{1/2}z)E_q(z).
\end{align}
We are interested in the normalized traces of integer powers
of the quantum monodromy matrix,
\begin{equation}
    \label{e:general-defect-trace}
    \boxed{
    \calI^{(p)}_{\bbS}(q;\bba)
    :=(q;q)^{2r}_{\infty}
    \Tr_{\mathrm{QT},\bba}
    \left[\tr_{\mathrm{vac}}\left(M_{\bbS}(q)^p\right)\right].
    }
\end{equation}
Here $\tr_{\mathrm{vac}}$ denotes the ordinary matrix trace
over the $N$ defect vacua. Applied term by term, the
quantum-torus trace $\Tr_{\mathrm{QT},\bba}$
projects onto the flavor charge lattice $\Gamma_f$, retaining
the dependence on the flavor fugacities $\bba$.

More explicitly, choosing a basis
$\{\gamma_{f_i}\}_{i=1}^{n_f}$ of $\Gamma_f$, with
$n_f=\operatorname{rank}\Gamma_f$, we define
\begin{equation}
    \Tr_{\mathrm{QT},\bba} X_\gamma
    =
    \begin{cases}
        \displaystyle\prod_{i=1}^{n_f}
        h_i(\bba)^{f_i(\gamma)},
        & \gamma\in\Gamma_f,\\[6pt]
        0, & \gamma\notin\Gamma_f,
    \end{cases}
\end{equation}
where $\gamma=\sum_i f_i(\gamma)\gamma_{f_i}$ for
$\gamma\in\Gamma_f$. The monomials $h_i(\bba)$
are given in \tabref{tab:flavconv}, where we abbreviate
$\Tr_{\mathrm{QT},\bba}$ to $\Tr_{\mathrm{QT}}$.

Since $M_\bbS(q)^{-1}=\calO_\bbS(q)$, the case $p=-1$
gives the trace entering the conjectural infrared formula
for the defect Schur index \cite{Cordova:2017ohl}. We study
positive integer powers $p$. We say that the direct
expansion stabilizes if only finitely many terms in the
BPS sum contribute up to any fixed order in $q$ after
taking both traces.

It is a priori unclear for which surface defects $\bbS$
the traces $\calI^{(p)}_{\bbS}$ satisfy, upon multiplication
by suitable prefactors, the same MLDEs as the corresponding
bulk traces. To investigate this question, we turn to the
$(A_1,A_n)$ Argyres--Douglas theories, which admit a family
of vortex surface defects $\bbS_k$ labeled by their vortex
number $k\in\bbZ_{\geq 0}$ \cite{Cordova:2017mhb}.
The case $k=0$ corresponds to the trivial defect, while
$k=1$ corresponds to the canonical surface defect.

\paragraph{The canonical surface defect.}

In the examples that follow, we restrict our attention
to the canonical surface defect $\bbS_1$. Before turning
to these examples, let us briefly review its BPS spectrum
and the corresponding wall-crossing factors entering
the monodromy operator.

In the class $\calS$ realization of the $(A_1,A_n)$
theories, the canonical surface defect is specified by
a point on the UV curve and has two massive
vacua~\cite{Gaiotto:2011tf}. Following~\cite{Cordova:2017ohl,Cordova:2017mhb}, we work
in a minimal BPS chamber in which the bulk spectrum consists
of $n$ hypermultiplets of charges $\gamma_1,\ldots,\gamma_n$,
together with their antiparticles. These charges form a
basis of $\Gamma$, with Dirac pairing
\begin{equation}
    \label{e:dirac-pairing}
    \langle\gamma_i,\gamma_j\rangle
    =(-1)^{i+1}
    \left(\delta_{j,i+1}+\delta_{j,i-1}\right).
\end{equation}
Equivalently, each arrow from $i$ to $j$ in the BPS
quivers of \figref{fig:bpsquivad} contributes
$\langle\gamma_i,\gamma_j\rangle=1$.

The defect supports an additional BPS particle of charge
$\gamma_1$ in the second vacuum and a
$\mathrm{U}(1)_C$-neutral BPS soliton interpolating between
the two vacua, together with their antiparticles.
Choosing the four-dimensional charge of the soliton to
vanish, the nonzero defect BPS indices are
\begin{equation}
    \omega_2(\gamma_1,1)=-\omega_2(-\gamma_1,-1)=-1,
    \qquad
    \mu_{12}(0,0)=-\mu_{21}(0,0)=1.
\end{equation}
The corresponding wall-crossing factors are therefore
\begin{equation}\label{e:canonical-4d}
    K^{4d}_{\pm\gamma_i}
    =E_q(X_{\pm\gamma_i})\,\mathbf{1}_2,
    \qquad i=1,\ldots,n,
\end{equation}
\begin{equation}\label{e:canonical-2d}
    \begin{aligned}
        K^{2d}_{\gamma_1}
        &=\begin{pmatrix}
            1 & 0\\
            0 & 1+q^{1/2}X_{\gamma_1}
        \end{pmatrix},
        &\qquad
        K^{2d}_{-\gamma_1}
        &=\begin{pmatrix}
            1 & 0\\
            0 & (1+q^{-1/2}X_{-\gamma_1})^{-1}
        \end{pmatrix},
        \\[6pt]
        S_{12}
        &=\begin{pmatrix}
            1 & -1\\
            0 & 1
        \end{pmatrix},
        &
        S_{21}
        &=\begin{pmatrix}
            1 & 0\\
            1 & 1
        \end{pmatrix},
    \end{aligned}
\end{equation}
where we abbreviate $S_{ij;0}$ to $S_{ij}$.

In the chosen half-plane, the soliton has the smallest
central charge phase, followed by the particles of charges
$\gamma_i$ with odd $i$ and then those with even $i$.
The opposite half-plane contains their antiparticles in
the same order. By \eqref{e:dirac-pairing}, charges with
indices of the same parity are mutually local, so their
relative ordering is immaterial.

For $(A_1,A_{2n+1})$, we use the two-vacuum BPS data
before the additional flavor twist of
\cite{Cordova:2017mhb}. In our
conventions, this twist acts as $a^2\mapsto a^2q^{-1/2}$
for $n=1$ and as $a\mapsto aq^{-1/2}$ otherwise.
We indicate any shifts of the fugacities explicitly.

\subsection{Rank-one Argyres--Douglas theories}

We first consider the rank-one theories
$(A_1,A_2)$, $(A_1,A_3)$ and $(A_1,D_4)$. Their generalized
Schur partition functions satisfy second-order unflavored
MLDEs, making them the simplest examples to
investigate the second solution.
Moreover, the presence of continuous flavor symmetries in
the latter two theories allows us to explore the role of
spectral flow in obtaining solutions of the flavored MLDEs.

Specializing \eqref{e:general-defect-trace} to rank one,
we write
\begin{equation}
    \label{e:trace-defintion}
    \calI^{(p)}_{\bbS}(q)
    =(q;q)_{\infty}^{2}\Tr M_{\bbS}(q)^p,
\end{equation}
where $\Tr$ denotes the combined trace over the defect
vacua and the quantum-torus algebra. We have suppressed
the dependence on the flavor fugacities.

As discussed in \seref{s:mscomputation}, the flavor charge
lattice $\Gamma_f$ is the radical of the Dirac pairing
and can therefore be determined directly from the BPS
quivers in \figref{fig:bpsquivad}. To evaluate the
quantum-torus trace, it suffices to specify the flavor
fugacity monomial associated with each basis element
of $\Gamma_f$. We use the conventions of
\cite{Cordova:2015nma}, summarized in
\tabref{tab:flavconv}.

\begin{table}[!t]
    \centering
    \renewcommand{\arraystretch}{2}
    \setlength{\tabcolsep}{7pt}
    \begin{tabular}{|c|c|c|c|}
        \hline
        Theory & Flavor symmetry
        & $\gamma_f$
        & $\Tr_{\mathrm{QT}}X_{\gamma_f}$ \\
        \hline\hline

        $(A_1,A_{2n})$
        & -- & -- & -- \\
        \hline

        $(A_1,A_{2n+1})$
        & $\mathrm{U}(1)$
        & $\displaystyle\sum_{j=0}^{n}
            (-1)^j\gamma_{2j+1}$
        & $(-1)^{n+1}a$ \\[5pt]
        \hline

        $(A_1,D_{2n+2})$
        & $\SU(2)\times \mathrm{U}(1)$
        & $\begin{gathered}
            \gamma_{2n+2}-\gamma_{2n+1}\\[5pt]
            \displaystyle\sum_{j=0}^{n}
            (-1)^j\gamma_{2j+1}
        \end{gathered}$
        & $\begin{gathered}
            b^2\\[12pt]
            (-1)^{n+1}a b^{(-1)^{n+1}}
        \end{gathered}$ \\[5pt]
        \hline

        $(A_1,D_{2n+1})$
        & $\SU(2)$
        & $\gamma_{2n+1}-\gamma_{2n}$
        & $a^2$ \\
        \hline
    \end{tabular}
    \caption{Generic flavor symmetries, bases of the
    flavor charge lattices, and quantum-torus trace
    conventions for the $(A_1,A_m)$ and $(A_1,D_m)$
    Argyres--Douglas theories.}
    \label{tab:flavconv}
\end{table}

The flavor symmetries of $(A_1,A_3)$ and $(A_1,D_4)$
enhance to $\SU(2)$ and $\SU(3)$, respectively.
For $(A_1,A_3)$, we accordingly replace $a$ by $a^2$
in \tabref{tab:flavconv}.
For the $(A_1,A_{2n})$ theories, the Dirac pairing is
nondegenerate, and hence only terms of vanishing total
charge contribute to the quantum-torus trace.

\subsubsection{\texorpdfstring{$(A_1,A_2)$}{(A1,A2)}}
\label{s:a1a2}

For the $(A_1,A_2)$ theory, we work in a chamber with two
bulk hypermultiplets of charges $\gamma_1$ and $\gamma_2$,
together with their antiparticles. As can be read off from \figref{fig:bpsquivad}, their Dirac
pairing is $\langle\gamma_1,\gamma_2\rangle
=-\langle\gamma_2,\gamma_1\rangle=1$.
In the presence of the canonical surface defect $\can$,
the spectrum additionally contains a 2d BPS particle of
charge $\gamma_1$ and a soliton interpolating between the two vacua.
Since the theory has no continuous flavor symmetry, only
terms of vanishing total charge contribute to the
quantum-torus trace.

The central charge phases increase in the order
$\gamma_{12},\gamma_1,\gamma_2$, where $\gamma_{12}$
denotes the soliton. Following the prescription of
\cite{Cordova:2017ohl, Cordova:2017mhb} and using
\eqref{e:monodromy-operator}, we obtain
\begin{equation}
    \label{e:invertingO}
    \begin{aligned}
        M_\can
        &=
        \left(
        S_{12}\,
        K^{2d}_{\gamma_1}
        K^{4d}_{\gamma_1}
        K^{4d}_{\gamma_2}\,
        S_{21}\,
        K^{2d}_{-\gamma_1}
        K^{4d}_{-\gamma_1}
        K^{4d}_{-\gamma_2}
        \right)^{-1}
        \\[6pt]
        &= E_q(X_{-\gamma_2})^{-1}
        \begin{pmatrix}
            E_q(X_{-\gamma_1})^{-1} & 0\\
            0 & E_q(q^{-1}X_{-\gamma_1})^{-1}
        \end{pmatrix}
        \begin{pmatrix}
            1 & 0\\
            -1 & 1
        \end{pmatrix}
        \\
        &\quad\times E_q(X_{\gamma_2})^{-1}
        \begin{pmatrix}
            E_q(X_{\gamma_1})^{-1} & 0\\
            0 & E_q(qX_{\gamma_1})^{-1}
        \end{pmatrix}
        \begin{pmatrix}
            1 & 1\\
            0 & 1
        \end{pmatrix}.
    \end{aligned}
\end{equation}
In the first equality, the first four factors correspond
to the BPS states in the chosen half-plane, while the
remaining four correspond to their antiparticles and the reverse soliton.
In the second equality, we have substituted the explicit wall-crossing factors in
\eqref{e:canonical-4d} and \eqref{e:canonical-2d}
and reversed their order upon inversion. The triangular
matrices arise from the soliton contributions, while the
shifts $X_{\pm\gamma_1}\rightarrow q^{\pm1}X_{\pm\gamma_1}$
in the second diagonal entries arise from the BPS particle
supported in the second vacuum and its antiparticle.
Here we have used the identity
$E_q(qz)=(1+q^{1/2}z)E_q(z)$.

Computing the normalized traces of the first few powers
of the monodromy matrix, we obtain
\begin{equation}
    \begin{aligned}
        \calI^{(1)}_{\can}(q)
        &=-1-q^2-q^3-q^4+O(q^5), \\
        \calI^{(2)}_{\can}(q)
        &=-7-34q-119q^2-322q^3+O(q^4), \\
        \calI^{(3)}_{\can}(q)
        &=26+299q+1702q^2+7475q^3+O(q^4), \\
        \calI^{(4)}_{\can}(q)
        &=57+1102q+9367q^2+57362q^3+O(q^4).
    \end{aligned}
\end{equation}
At $p=5$, the direct expansion fails to stabilize.\footnote{
    This is consistent with the divergence of the generalized Schur
    partition function of this theory at $\alpha=-5$.
}

Motivated by \conref{conj:trace_monodromy}, we now consider
the MLDE \eqref{e:a1a2mlde} at $\alpha=-p$.
The corresponding MLDO is
\begin{equation}
    D^{(2)}_q+
    \left(5-\frac{36}{5}p^2\right)\efour,
\end{equation}
with indicial exponents
\begin{equation}
    \rho_{\mathrm{bulk}}=\frac{1}{12}-\frac{p}{10},
    \qquad
    \rho_{\mathrm{def}}=\frac{1}{12}+\frac{p}{10}.
\end{equation}
The first exponent corresponds to the bulk trace and the
second to the canonical defect. We have checked to several
orders in $q$ that the operator annihilates
\begin{equation}
    \label{e:chara1a2defect}
    \chi^{(p)}(q)
    =q^{\frac{1}{12}+\frac{p}{10}}\calI^{(p)}_{\can}(q).
\end{equation}

The bulk exponent and the generalized central charge satisfy
$\rho_{\mathrm{bulk}}=-c_{2d}(-p/5)/24$.
Motivated by the characteristic prefactor
$q^{-c_{2d}/24+h}$ of a VOA module character, we can
therefore associate a generalized conformal weight $h$
with the defect solution,
\begin{equation}
    h=\rho_{\mathrm{def}}-\rho_{\mathrm{bulk}}=\frac{p}{5}.
\end{equation}

Remarkably, for different values of $p$, the solutions
$\chi^{(p)}$ agree, up to an overall sign, with characters
of modules of different VOAs, including the level-one VOAs
associated with $G_2$, $F_4$ and $E_{7+1/2}$ in the extended
Deligne--Cvitanovi\'c exceptional series \cite{Lee:2023owa}.
We summarize these character identifications in
\tabref{t:a1a2chars}. See also \cite{Kim:2024dxu,Kim:2026thh}
for related observations involving three-dimensional half-indices
and four-point functions.
\begin{table}[htbp]
    \centering
    \renewcommand{\arraystretch}{1.5}
    \setlength{\tabcolsep}{10pt}
    \begin{tabular}{|c|c|c|}
        \hline
        $p$ & Character & Expansion \\
        \hline\hline
        1 & $\chi_0^{\calM(2,5)}$
        & $q^{11/60}(1+q^2+q^3+q^4+\cdots)$ \\
        \hline
        2 & $\chi_{\mathbf{7}}^{(G_2)_1}$
        & $q^{17/60}(7+34q+119q^2+322q^3+\cdots)$ \\
        \hline
        3 & $\chi_{\mathbf{26}}^{(F_4)_1}$
        & $q^{23/60}(26+299q+1702q^2+7475q^3+\cdots)$ \\
        \hline
        4 & $\chi_{4/5}^{(E_{7+1/2})_1}$
        & $q^{29/60}(57+1102q+9367q^2+57362q^3+\cdots)$ \\
        \hline
    \end{tabular}
    \caption{VOA module characters that agree, up to an
    overall sign and to the orders computed, with the
    solutions $\chi^{(p)}$ defined in \eqref{e:chara1a2defect}.}
    \label{t:a1a2chars}
\end{table}

\subsubsection{\texorpdfstring{$(A_1,A_3)$}{(A1,A3)}}

The $(A_1,A_3)$ theory has an $\SU(2)$ flavor symmetry.
In the basis $\{\gamma_1,\gamma_2,\gamma_3\}$ of the
four-dimensional charge lattice, the Dirac pairing is
given by
\begin{equation}
    \langle\gamma_i,\gamma_j\rangle =
    \begin{pmatrix}
        0 & 1 & 0 \\
        -1 & 0 & -1 \\
        0 & 1 & 0
    \end{pmatrix}.
\end{equation}
The kernel of this matrix is one-dimensional and is
generated by the flavor charge
\begin{equation}
    \label{e:flavora1a3}
    \gamma_f=\gamma_1-\gamma_3.
\end{equation}
As discussed above, we set
$\Tr_{\mathrm{QT}}X_{\gamma_f}=a^2$.

We again consider the canonical two-vacuum surface defect.
The central charge phases increase in the order
$\gamma_{12},\gamma_1,\gamma_3,\gamma_2$. Following the
same prescription as in \seref{s:a1a2}, we obtain
\begin{equation}
        M_\can=\Bigl(
        S_{12}\,
        K^{2d}_{\gamma_1}
        K^{4d}_{\gamma_1}
        K^{4d}_{\gamma_3}
        K^{4d}_{\gamma_2} S_{21}\,
        K^{2d}_{-\gamma_1}
        K^{4d}_{-\gamma_1}
        K^{4d}_{-\gamma_3}
        K^{4d}_{-\gamma_2}
        \Bigr)^{-1}.
\end{equation}

The normalized traces of the first two powers of the
monodromy matrix have the following $q$-expansions,
\begin{equation}
    \begin{aligned}
        \calI^{(1)}_{\can}(q;a)
        &=-2-a^{-2}
        -\left(4+4a^{-2}+a^2\right)q\\
        &\quad-\left(12+9a^{-2}+2a^{-4}+4a^2\right)q^2\\
        &\quad-\left(24+20a^{-2}+4a^{-4}+9a^2\right)q^3
        +O(q^4).
    \end{aligned}
\end{equation}

\begin{equation}
    \begin{aligned}
        \calI^{(2)}_{\can}(q;a)
        &=-\left(10+16a^{-2}+a^{-4}\right)\\
        &\quad-\left(16a^2+140+176a^{-2}+46a^{-4}\right)q\\
        &\quad-\left(a^4+176a^2+862+1072a^{-2}
        +357a^{-4}+16a^{-6}\right)q^2\\
        &\quad-\left(46a^4+1072a^2+4132+4928a^{-2}
        +1958a^{-4}+176a^{-6}\right)q^3\\
        &\quad+O(q^4).
    \end{aligned}
\end{equation}
At $p=3$, the direct expansion fails to stabilize.

Specializing \eqref{e:a1a3-mlde} to $\alpha=-p$, we
obtain the following FMLDO,
\begin{equation}
    D_q^{(2)}
    -2p \epthree(a^2)D_a
    -8p^2 \epfour(a^2)
    +(5-12p^2)\efour.
\end{equation}
For $p=1,2$, we have verified to several orders
in the $q$-expansion that this operator annihilates
$q^{\frac{1}{12}+\frac{p}{6}}
a^{\frac{2p}{3}}\calI^{(p)}_{\can}(q;a)$.

We obtain two further solutions by spectral flow
\cite{Cordova:2017mhb}, which amounts to shifting the
flavor fugacity by a power of $q$ and multiplying the
character by an appropriate monomial prefactor. We write
the three solutions as
\begin{equation}
    \label{e:a1a3traces}
    \begin{aligned}
        \chi^{(p)}_{\mathrm{no\ shift}}(q;a)
        &=-q^{\frac{1}{12}+\frac{p}{6}}
        a^{\frac{2p}{3}}\calI^{(p)}_{\can}(q;a),
        \\[5pt]
        \chi^{(p)}_{\mathrm{+\ shift}}(q;a)
        &=q^{\frac{p}{3}}a^{\frac{4p}{3}}
        \chi^{(p)}_{\mathrm{no\ shift}}(q;aq^{1/2}),
        \\[5pt]
        \chi^{(p)}_{\mathrm{-\ shift}}(q;a)
        &=q^{\frac{p}{3}}a^{-\frac{4p}{3}}
        \chi^{(p)}_{\mathrm{no\ shift}}(q;aq^{-1/2}).
    \end{aligned}
\end{equation}

At each $p$ we compute only the unshifted trace directly
from the defect BPS spectrum. The other two expressions
are its spectral flows. We implement the fugacity shifts
before truncating in $q$, since the shifts change the
$q$-degree of each charged term.

For $p=1,2$, these solutions agree with the characters
of modules of $\widehat{\su}(3)_1$ and $(E_6)_1$, respectively,
both belonging to the Deligne--Cvitanovi\'c exceptional
series. We summarize these identifications in
\tabref{t:a1a3hchars}. We have checked these relations
to several orders in the $q$-expansion.

The two non-vacuum characters
$\chi^{(p)}_{\mathrm{no\ shift}}$ and
$\chi^{(p)}_{\mathrm{-\ shift}}$ are exchanged under
$a\mapsto a^{-1}$ and hence coincide in the unflavored
limit, in agreement with the analysis of
\seref{s:fmlde}. The two independent solutions that
remain in this limit satisfy the second-order MLDE
associated with the differential operator
\begin{equation}
    D_q^{(2)}+(5-20p^2)\efour,
\end{equation}
which is the unflavored version of \eqref{e:a1a3-mlde}
at $\alpha=-p$.

\begin{table}[!t]
    \centering
    \renewcommand{\arraystretch}{1.6}
    \setlength{\tabcolsep}{8pt}
    \begin{tabular}{|c|c|c|c|c|}
        \hline
        $p$ & Affine algebra
        & $\chi^{(p)}_{\mathrm{+\ shift}}(q;a)$
        & $\chi^{(p)}_{\mathrm{no\ shift}}(q;a)$
        & $\chi^{(p)}_{\mathrm{-\ shift}}(q;a)$ \\
        \hline\hline
        1 & $\widehat{\su}(3)_1$
        & $\mathbf{1}$
        & $\mathbf{3}$
        & $\overline{\mathbf{3}}$ \\
        \hline
        2 & $(E_6)_1$
        & $\mathbf{1}$
        & $\mathbf{27}$
        & $\overline{\mathbf{27}}$ \\
        \hline
    \end{tabular}
    \caption{The canonical surface-defect monodromy trace and
its spectral flows in \eqref{e:a1a3traces} reproduce,
to the orders computed, the flavored characters of
$\widehat{\su}(3)_1$ at $p=1$ and $(E_6)_1$ at $p=2$.
The corresponding flavor fugacities are specialized to
$(t^2,t)$ and $(t^4,t^3,t^5,t^6,t^4,t^2)$, respectively,
with $t=a^{-2/3}$. The characters were computed using
SageMath \cite{sagemath}.}
    \label{t:a1a3hchars}
\end{table}

\subsubsection{\texorpdfstring{$(A_1,D_4)$}{(A1,D4)}}
\label{s:a1d4}

For the $(A_1,D_4)$ theory, we find that four distinct
solutions of the FMLDE can be obtained from the bulk
monodromy trace and its spectral flows. In particular,
we will not need to introduce a nontrivial surface defect
in this example. The Dirac pairing can be read off from the $D_4$ BPS
quiver in \figref{fig:bpsquivad},
\begin{equation}
    \langle\gamma_i,\gamma_j\rangle =
    \begin{pmatrix}
        0 & 1 & 0 & 0\\
        -1 & 0 & -1 & -1\\
        0 & 1 & 0 & 0\\
        0 & 1 & 0 & 0
    \end{pmatrix}.
\end{equation}

The kernel of this matrix is two-dimensional, in agreement
with the rank of the $\SU(3)$ flavor symmetry. We choose
$\gamma_1-\gamma_3$ and $\gamma_1-\gamma_4$ as a basis
of the flavor charge lattice. Since
$\gamma_1-\gamma_4=(\gamma_1-\gamma_3)-(\gamma_4-\gamma_3)$,
the conventions in \tabref{tab:flavconv} give
\begin{equation}
    \Tr_{\mathrm{QT}}X_{\gamma_1-\gamma_3}=ab,
    \qquad
    \Tr_{\mathrm{QT}}X_{\gamma_1-\gamma_4}=a/b.
\end{equation}

The bulk quantum monodromy operator is given by
\begin{equation}
    M_{\mathrm{bulk}}=
    \left(
    K^{4d}_{\gamma_1}
    K^{4d}_{\gamma_3}
    K^{4d}_{\gamma_4}
    K^{4d}_{\gamma_2}
    K^{4d}_{-\gamma_1}
    K^{4d}_{-\gamma_3}
    K^{4d}_{-\gamma_4}
    K^{4d}_{-\gamma_2}
    \right)^{-1}.
\end{equation}
Computing its normalized trace, we find
\begin{equation}
    \begin{aligned}
        \calI^{(1)}_{\mathrm{bulk}}(q;a,b)
        &:=(q;q)_\infty^2
        \Tr_{\mathrm{QT},\bba}M_{\mathrm{bulk}}
        \\
        &=1+\Bigl[
        10+3(b^2+b^{-2})
        +3(a+a^{-1})(b+b^{-1})
        \Bigr]q\\
        &\quad+\Bigl[
        38+a^2+a^{-2}
        +15(b^2+b^{-2})\\
        &\qquad\quad
        +(a+a^{-1})(b^3+b^{-3}+15b+15b^{-1})
        \Bigr]q^2
        +O(q^3).
    \end{aligned}
\end{equation}

We have verified to several orders in the $q$-expansion
that $q^{-1/6}\calI^{(1)}_{\mathrm{bulk}}(q;a,b)$
solves the FMLDE \eqref{e:a1d4-mlde} at $\alpha=-1$.
Moreover, this solution agrees, to the orders checked,
with the vacuum character of $\widehat{\so}(8)_1$
evaluated at $(a,b,b,b)$ in the standard orthonormal
weight basis.

This identification suggests a natural way to obtain
additional solutions by spectral flow. Recall that the
four irreducible modules of $\widehat{\so}(8)_1$ correspond
to the four cosets of the $D_4$ root lattice in its weight
lattice. The three non-vacuum characters can therefore
be obtained from the vacuum character by spectral flow.
Specializing the flavor fugacities to $(a,b,b,b)$, we
propose the following identifications,
\begin{equation}
    \label{e:a1d4-spectral-flows}
    \begin{aligned}
        \chi_{\mathbf{1}}(q;a,b)
        &=q^{-1/6}\calI^{(1)}_{\mathrm{bulk}}(q;a,b)
        &&=\chi^{\so(8)}_{\mathrm{vacuum}}(q;a,b),
        \\[5pt]
        \chi_{\mathrm v}(q;a,b)
        &=q^{1/2}a\,
        \chi_{\mathbf{1}}(q;aq,b)
        &&=\chi^{\so(8)}_{\mathrm{vector}}(q;a,b),
        \\[5pt]
        \chi_{\mathrm s}(q;a,b)
        &=q^{1/2}a^{1/2}b^{3/2}\,
        \chi_{\mathbf{1}}(q;aq^{1/2},bq^{1/2})
        &&=\chi^{\so(8)}_{\mathrm{spinor}}(q;a,b),
        \\[5pt]
        \chi_{\mathrm c}(q;a,b)
        &=q^{1/2}a^{-1/2}b^{3/2}\,
        \chi_{\mathbf{1}}(q;aq^{-1/2},bq^{1/2})
        &&=\chi^{\so(8)}_{\mathrm{conjugate}}(q;a,b).
    \end{aligned}
\end{equation}
We have verified these identifications and checked that
all four characters satisfy the FMLDE \eqref{e:a1d4-mlde}
at $\alpha=-1$ to several orders in $q$.

As in the $(A_1,A_3)$ example, the number of independent
solutions decreases upon turning off the flavor fugacities.
In the present case, triality of $\so(8)$ implies that
the three non-vacuum characters coincide in the unflavored
limit. Explicitly, we obtain
\begin{equation}
    \begin{aligned}
        \chi_{\mathbf{1}}(q;1,1)
        &=q^{-\frac16}\left(
        1+28q+134q^2+568q^3+1809q^4+O(q^5)
        \right),\\[5pt]
        \chi_{\mathrm v}(q;1,1)
        &=\chi_{\mathrm s}(q;1,1)
        =\chi_{\mathrm c}(q;1,1)\\
        &=q^{\frac13}\left(
        8+64q+288q^2+1024q^3+3152q^4+O(q^5)
        \right).
    \end{aligned}
\end{equation}
Thus, the four flavored solutions reduce to two independent
solutions of the second-order unflavored MLDE, whose
differential operator at $\alpha=-1$ is
\begin{equation}
    \label{e:A1D4MLDE}
    D_q^{(2)}-40\efour.
\end{equation}

\subsection{Higher-rank Argyres--Douglas theories}

We next consider the rank-two theories $(A_1,A_4)$ and
$(A_1,A_5)$. As discussed in \cite{Deb:2025ddc}, their
unflavored generalized Schur partition functions are
obtained from those of conformal $\USp(4)$ and $\SU(3)$
SQCD, respectively, by rescaling $\alpha$.
\subsubsection{\texorpdfstring{$(A_1,A_4)$}{(A1,A4)}}
\label{s:a1a4}

For the $(A_1,A_4)$ theory, the Dirac pairing
\eqref{e:dirac-pairing} takes the form
\begin{equation}
    \langle\gamma_i,\gamma_j\rangle=
    \begin{pmatrix}
        0 & 1 & 0 & 0\\
        -1 & 0 & -1 & 0\\
        0 & 1 & 0 & 1\\
        0 & 0 & -1 & 0
    \end{pmatrix}.
\end{equation}
This matrix is nondegenerate, in agreement with the
absence of continuous flavor symmetry. We therefore
consider only the unflavored MLDE.

In the presence of the canonical surface defect $\can$,
the central charge phases increase in the order
$\gamma_{12},\gamma_1,\gamma_3,\gamma_2,\gamma_4$. Using the wall-crossing factors in
\eqref{e:canonical-4d} and \eqref{e:canonical-2d}, we obtain
\begin{equation}
        M_\can
        =\Bigl(
        S_{12}\,
        K^{2d}_{\gamma_1}
        K^{4d}_{\gamma_1}
        K^{4d}_{\gamma_3}
        K^{4d}_{\gamma_2}
        K^{4d}_{\gamma_4}
        S_{21}\,
        K^{2d}_{-\gamma_1}
        K^{4d}_{-\gamma_1}
        K^{4d}_{-\gamma_3}
        K^{4d}_{-\gamma_2}
        K^{4d}_{-\gamma_4}
        \Bigr)^{-1}.
\end{equation}
The normalized traces of the first two powers of the
monodromy matrix are
\begin{equation}
    \begin{aligned}
        \calI^{(1)}_{\can}(q)
        &=-3-8q-21q^2-42q^3-87q^4+O(q^5),\\
        \calI^{(2)}_{\can}(q)
        &=-13-364q-3302q^2-21112q^3
        -105144q^4+O(q^5).
    \end{aligned}
\end{equation}
At $p=3$, the direct expansion fails to stabilize.

Setting $\alpha=-p/7$ in the coefficients of the
third-order MLDE given in \cite{Deb:2025ddc},
we obtain the MLDO
\begin{equation}
    D_q^{(3)}
    +\left(20-\frac{240}{7}p^2\right)
    \efour D_q^{(1)}
    +\left(
    140-240p^2-\frac{3200}{49}p^3
    \right)\esix.
\end{equation}
For $p=1,2$, we find that this operator annihilates
\begin{equation}
    \label{e:a1a4defect}
    \chi^{(p)}(q)
    =-q^{\frac{1}{6}+\frac{p}{21}}
    \calI^{(p)}_{\can}(q),
\end{equation}
where the exponent of $q$ is one of the three indicial
exponents of the MLDE, and the overall sign is chosen
so that the leading coefficient is positive.

\begin{table}[!t]
    \centering
    \renewcommand{\arraystretch}{1.8}
    \setlength{\tabcolsep}{14pt}
    \begin{tabular}{|c|c|c|c|c|}
        \hline
        $p$ & Algebra & $c_{2d}$ & $h$ & $\chi^{(p)}(q)$ \\
        \hline\hline
        $1$
        & $\mathfrak{osp}(1|4)_1$
        & $\frac{12}{7}$
        & $\frac{2}{7}$
        & $-q^{3/14}\calI^{(1)}_{\can}(q)$ \\
        \hline
        $2$
        & $(X_1)_1$
        & $\frac{52}{7}$
        & $\frac{4}{7}$
        & $-q^{11/42}\calI^{(2)}_{\can}(q)$ \\
        \hline
    \end{tabular}
    \caption{The $(A_1,A_4)$ defect solutions
    \eqref{e:a1a4defect} and their proposed module
    interpretations. The corresponding series appear in
    \cite[eq.~(4.17)]{Duan:2022ltz} and
    \cite[eq.~(8.11)]{Lee:2024fxa}, respectively.}
    \label{tab:usp4}
\end{table}

The proposed character identifications are summarized in
\tabref{tab:usp4}. The corresponding conformal weights
$h=2p/7$ agree with those obtained in \cite{Kim:2026thh}
using the 2d/2d correspondence. For $p=2$, the same
character was also obtained from a half-index with a
Wilson line insertion \cite{Kim:2024dxu}.

\subsubsection{\texorpdfstring{$(A_1,A_5)$}{(A1,A5)}}
\label{s:a1a5}

The $(A_1,A_5)$ theory has a $\mathrm{U}(1)$ flavor symmetry.
At the ordinary Schur point, its index is the vacuum character of
the $\mathcal B_4$ algebra, up to the vacuum prefactor
\cite{Buican:2015ina,Creutzig:2017qyf}.
Using \eqref{e:dirac-pairing} and the conventions of
\tabref{tab:flavconv}, we obtain
\begin{equation}
    \gamma_f=\gamma_1-\gamma_3+\gamma_5,
    \qquad
    \Tr_{\mathrm{QT}}X_{\gamma_f}=-a.
\end{equation}
Although we will only consider the unflavored MLDE in
this example, it will be useful to retain the flavor
dependence of the monodromy traces when identifying
the corresponding VOA characters.

In the presence of the canonical surface defect $\can$,
the central charge phases increase in the order
$\gamma_{12},\gamma_1,\gamma_3,\gamma_5,\gamma_2,\gamma_4$.
Proceeding as in the $(A_1,A_3)$ example, we obtain
\begin{equation}
    \label{e:a1a5trace}
    \begin{aligned}
        \calI^{(1)}_{\can}(q;a)
        &=-4+\frac{4}{a}q^{1/2}-24q
        +\left(\frac{24}{a}+4a\right)q^{3/2}-88q^2
        +\left(\frac{88}{a}+24a\right)q^{5/2}\\
        &\quad-\left(272+\frac{4}{a^2}\right)q^3
        +O(q^{7/2}).
    \end{aligned}
\end{equation}
At $p=2$, the direct expansion fails to stabilize.

Specializing the fourth-order unflavored MLDE of
\cite{Deb:2025ddc} to $\alpha=-1/4$,
we obtain the indicial exponents
\begin{equation}
    -\frac{7}{48}~,~
    \frac{5}{48}~,~
    \frac{11}{48}~,~
    \frac{17}{48}.
\end{equation}
The bulk and canonical defect traces correspond to the
first and third exponents, respectively. Interpreting
these as $-c_{2d}/24$ and $-c_{2d}/24+h$ gives
\begin{equation}
    c_{2d}=\frac72,\qquad h=\frac38.
\end{equation}

To identify the corresponding VOA, we compare the
flavored defect trace with the bulk trace,
\begin{equation}
    \label{e:a1a5bulk}
    \calI^{(1)}_{\mathrm{bulk}}(q;a)
    =1+11q-5(a+a^{-1})q^{3/2}+O(q^2).
\end{equation}
The coefficient of $q$ suggests a level-one $\so(5)$
current algebra and a $\mathrm{U}(1)$ current. These account for
$10+1=11$ currents, with Sugawara central charges adding
up to $5/2+1=7/2$. Furthermore, the
coefficient of $q^{3/2}$ suggests fermionic generators
transforming in the vector representation of $\so(5)$
with $\mathrm{U}(1)$ charges $\pm1$, while the leading coefficient
of the defect trace \eqref{e:a1a5trace} suggests the
spinor representation of $\so(5)$.

\begin{table}[!t]
    \centering
    \renewcommand{\arraystretch}{1.5}
    \setlength{\tabcolsep}{8pt}
    \begin{tabular}{|c|c|c|c|}
        \hline
        $\rho$ & $h$ & Solution & Normalized trace \\
        \hline\hline
        $-7/48$ & $0$ & $\chi_0(q;1)$
        & $q^{-7/48}\calI^{(1)}_{\mathrm{bulk}}(q;1)$ \\
        \hline
        $5/48$ & $1/4$ & $q^{1/4}\chi_0(q;q)$
        & $q^{5/48}\calI^{(1)}_{\mathrm{bulk}}(q;q)$ \\
        \hline
        $11/48$ & $3/8$ & $\chi_{3/8}(q;1)$
        & $-q^{11/48}\calI^{(1)}_{\can}(q;1)$ \\
        \hline
        $17/48$ & $1/2$ & $-q\,\chi_0(q;q^2)$
        & $-q^{41/48}\calI^{(1)}_{\mathrm{bulk}}(q;q^2)$ \\
        \hline
    \end{tabular}
    \caption{The four solutions of the unflavored
    $(A_1,A_5)$ MLDE at $\alpha=-1/4$.}
    \label{tab:a1a5flows}
\end{table}

These observations motivate us to consider a
simple-current extension~\cite{CKL} of the product VOA
$L_1(\so(5))\otimes V_{2\sqrt{2}\bbZ}$.
Let $\chi^{\so(5)}_{\mathbf{1}}(q)$,
$\chi^{\so(5)}_{\mathbf{5}}(q)$ and
$\chi^{\so(5)}_{\mathbf{4}}(q)$ denote the unflavored
vacuum, vector and spinor characters of $L_1(\so(5))$,
respectively, and let
\begin{equation}
    \label{e:a1a5lattice}
    \Theta_i(q;a)
    =\frac{1}{\eta(\tau)}
    \sum_{n\in\bbZ}
    a^{2n+i/4}q^{(2n+i/4)^2},
    \qquad i\in\bbZ/8\bbZ,
\end{equation}
denote the characters of the irreducible modules of
the lattice VOA. We extend the product VOA by the
order-two simple current with character
$\chi^{\so(5)}_{\mathbf{5}}(q)\Theta_4(q;a)$.
Its lowest-weight states have conformal weight $3/2$
and carry precisely the flavor charges appearing at
order $q^{3/2}$ in \eqref{e:a1a5bulk}.

The vacuum character of the resulting vertex operator
superalgebra (we use the term character to include
supercharacters whenever appropriate) is
\begin{equation}
    \chi_0(q;a)
    =\chi^{\so(5)}_{\mathbf{1}}(q)\Theta_0(q;a)
    -\chi^{\so(5)}_{\mathbf{5}}(q)\Theta_4(q;a).
\end{equation}
This agrees with the normalized bulk trace
$q^{-7/48}\calI^{(1)}_{\mathrm{bulk}}(q;a)$.

Turning to the defect trace, let $Q$ denote the
$\mathrm{U}(1)$ charge of the lowest-weight states.
Since the spinor module of $L_1(\so(5))$ has conformal
weight $5/16$, we have $5/16+Q^2=3/8$ by
\eqref{e:a1a5lattice}. The factor $a^{-1}q^{1/2}$
in the next term of \eqref{e:a1a5trace} lowers the
charge by one and increases the conformal weight by
$1/2$. Thus $(Q-1)^2-Q^2=1/2$, fixing $Q=1/4$.

Defining
\begin{equation}
    \label{e:a1a5character}
    \chi^{(1)}(q;a)
    =-a^{1/4}q^{11/48}\calI^{(1)}_{\can}(q;a),
\end{equation}
we find agreement, to the orders computed, with the
non-vacuum character
\begin{equation}
    \chi_{3/8}(q;a)
    =\chi^{\so(5)}_{\mathbf{4}}(q)\left[
    \Theta_1(q;a)-\Theta_5(q;a)
    \right],
\end{equation}
where $\chi^{\so(5)}_{\mathbf{4}}(q)=2^{-1/2}
(\vartheta_2(\tau)/\eta(\tau))^{5/2}$.

We obtain the two remaining solutions by shifting the
flavor fugacity in the vacuum character. From
\eqref{e:a1a5lattice}, the shift $a\to aq^\ell$ amounts
to shifting the lattice charges by $\ell/2$, up to an
overall prefactor. More explicitly,
\begin{equation}
    q^{\ell^2/4}a^{\ell/2}\Theta_i(q;aq^\ell)
    =\Theta_{i+2\ell}(q;a),\qquad \ell\in\bbZ.
\end{equation}

Taking $\ell=1,2$ and setting $a=1$ gives the two
remaining solutions listed in \tabref{tab:a1a5flows}.
It remains to be seen whether these two solutions can
also be obtained directly from monodromy traces in the
presence of suitable surface defects.

\section*{Acknowledgements}
We would like to thank Aryaman Mishra for his collaboration during the
early stages of this project. We are grateful to Leonardo Rastelli and
Shlomo S. Razamat for insightful discussions. The work of AD is
supported by World Premier International Research Center Initiative
(WPI Initiative), MEXT, Japan. The work of YS is supported in part by
NSF grant PHY-2210533.
The authors used ChatGPT (OpenAI) to assist with computational aspects
of this work and with the preparation and editing of the manuscript.

\appendix

\section{Notation and conventions}
\label{a:notations}

In this appendix, we collect our conventions for the special
functions and differential operators used throughout the paper.

\paragraph{Fugacities and special functions.}

We denote flavor fugacities by $a,b,c,\ldots$ or, when
convenient, by $a_i$, and write $\bba$ for the full set.
We use $z_i$ for gauge fugacities.

We use the conventions
\begin{equation}
    q=e^{2\pi i\tau},\qquad
    a=e^{2\pi i u},\qquad
    a_i=e^{2\pi i u_i},
\end{equation}
and define the logarithmic derivatives
\begin{equation}
    D_q:=q\frac{\partial}{\partial q},\qquad
    D_a:=a\frac{\partial}{\partial a},\qquad
    D_i\equiv D_{a_i}:=a_i\frac{\partial}{\partial a_i}.
\end{equation}
Unless otherwise specified, $D_q$ acts at fixed flavor
fugacities.

Our conventions for the $q$-Pochhammer symbol, the Dedekind
eta function and the Jacobi theta functions are
\begin{align}
    (x;q)_n&=\prod_{j=0}^{n-1}(1-xq^j),
    \qquad \eta(\tau)=q^{1/24}(q;q)_\infty,\\
    \vartheta_1(u|\tau)
    &=-i\sum_{n\in\bbZ}(-1)^n
    q^{\frac12(n+\frac12)^2}a^{n+\frac12},\\
    \vartheta_2(u|\tau)
    &=\sum_{n\in\bbZ}
    q^{\frac12(n+\frac12)^2}a^{n+\frac12},\\
    \vartheta_3(u|\tau)
    &=\sum_{n\in\bbZ}q^{n^2/2}a^n,\\
    \vartheta_4(u|\tau)
    &=\sum_{n\in\bbZ}(-1)^n q^{n^2/2}a^n.
\end{align}
We abbreviate $\vartheta_i(0|\tau)$ to $\vartheta_i(\tau)$.
A prime denotes differentiation with respect to the first
argument.

\paragraph{Eisenstein series and modular derivatives.}

We normalize the Eisenstein series as
\begin{equation}
    \label{e:u-eisenstein}
    \bbE_{2k}(\tau)
    :=-\frac{B_{2k}}{(2k)!}
    +\frac{2}{(2k-1)!}
    \sum_{n\geq1}\frac{n^{2k-1}q^n}{1-q^n},
\end{equation}
where $B_{2k}$ are the Bernoulli numbers. In particular,
\begin{equation}
    \etwo=-\frac{1}{12}+O(q),\qquad
    \efour=\frac{1}{720}+O(q),\qquad
    \esix=-\frac{1}{30240}+O(q).
\end{equation}
The Ramanujan--Serre derivative acting on modular forms of
weight $k$ and its iterates acting on functions of weight
zero are defined by
\begin{equation}
    \label{e:iterated-serre}
    \partial_k:=D_q+k\etwo(\tau),\qquad
    D_q^{(k)}:=\partial_{2k-2}\cdots\partial_2\partial_0,
    \qquad D_q^{(0)}:=1.
\end{equation}

\paragraph{Twisted Eisenstein series.}

We use the conventions of \cite{Pan:2023jjw} for the twisted
Eisenstein series of \cite{MTZ}. For $k\geq1$ and $\phi=e^{2\pi i\lambda}$, with
$0\leq\lambda<1$, we define
\begin{equation}
    \begin{aligned}
        E_k\!\begin{bmatrix}\phi\\ \theta\end{bmatrix}(\tau)
        :={}&-\frac{B_k(\lambda)}{k!}
        +\frac{1}{(k-1)!}
        \sum_{n\geq0}'\frac{(n+\lambda)^{k-1}
        \theta^{-1}q^{n+\lambda}}
        {1-\theta^{-1}q^{n+\lambda}}\\
        &+\frac{(-1)^k}{(k-1)!}
        \sum_{n\geq1}\frac{(n-\lambda)^{k-1}
        \theta q^{n-\lambda}}
        {1-\theta q^{n-\lambda}},
    \end{aligned}
\end{equation}
where $B_k(\lambda)$ are the Bernoulli polynomials and the
prime indicates that the $n=0$ term is omitted when
$\phi=\theta=1$. Throughout the paper, we use the shorthand
\begin{equation}
    E_k^\pm(a):=
    E_k\!\begin{bmatrix}\pm1\\a\end{bmatrix}(\tau).
\end{equation}
These functions satisfy
\begin{equation}
    E_k^\pm(a^{-1})=(-1)^k E_k^\pm(a),
    \qquad
    E_{2k}^+(1)=\bbE_{2k}(\tau),
\end{equation}
where the first identity holds away from poles. In particular,
$E_{2k+1}^\pm(1)=0$ for $k\geq1$, and $E_1^-(1)=0$.
The function $\epone(a)$ has a simple pole at $a=1$.

\paragraph{Root systems and flavor derivatives.}

In an orthonormal basis $\{e_i\}_{i=1}^n$, we realize
the root systems $D_n$ and $A_{n-1}$ as
\begin{equation}
    \label{e:root-system}
    \begin{aligned}
        \Delta_{D_n}
        &:=\{\pm e_i\pm e_j:1\leq i<j\leq n\},\\
        \Delta_{A_{n-1}}
        &:=\{e_i-e_j:1\leq i,j\leq n,\ i\ne j\}.
    \end{aligned}
\end{equation}
Both signs of every root are included. For a root
$\beta=\sum_{i=1}^n\beta_i e_i$, we define the corresponding
flavor fugacity monomial and directional derivative by
\begin{equation}
    \bba^\beta:=\prod_{i=1}^n a_i^{\beta_i},
    \qquad
    D_\beta:=\sum_{i=1}^n\beta_iD_i.
\end{equation}

\bibliographystyle{JHEP}
\bibliography{ref}

\end{document}